\documentclass[aps,prd,reprint,superscriptaddress,nofootinbib,floatfix,longbibliography]{revtex4-2}
\usepackage{amsmath,amssymb,bm,graphicx,placeins}
\newcommand{\thetak}{\theta_{\kappa}}

\newcommand{\dd}{\mathrm{d}}

\newcommand{\Tr}{\operatorname{Tr}}
\newcommand{\ReOp}{\operatorname{Re}}
\newcommand{\diag}{\operatorname{diag}}
\newcommand{\ket}[1]{\lvert #1\rangle}
\newcommand{\bra}[1]{\langle #1\rvert}
\newcommand{\vct}[1]{\boldsymbol{#1}}
\newcommand{\xh}{\hat{\mathbf{x}}}
\newcommand{\yh}{\hat{\mathbf{y}}}
\newcommand{\zh}{\hat{\mathbf{z}}}
\newcommand{\nh}{\hat{\mathbf{n}}}
\newcommand{\that}{\hat{\mathbf{t}}}
\newcommand{\tgt}{\ket{\Psi_z}}
\newcommand{\thetae}{\theta_e^*}
\newcommand{\epsr}{\varepsilon_r}
\newcommand{\Trsp}{\mathsf{T}}
\newcommand{\bigO}{\mathcal{O}}
\newcommand{\Hopt}{\mathcal{H}}
\newcommand{\bin}{\mathcal{B}}
\newcommand{\pathket}[1]{\ket{#1}_{\mathrm{p}}}
\newcommand{\pathbra}[1]{{}_{\mathrm{p}}\!\bra{#1}}

\usepackage[colorlinks=true,linkcolor=blue,citecolor=blue,urlcolor=blue]{hyperref}
\newcommand{\tooldisclosure}{DeepSeek, ChatGPT, and OpenAI Codex assisted with the spin-amplitude derivations, numerical programs and checks, literature review, figures, and manuscript preparation.}
\begin{document}
\title{Momentum coherence and spin entanglement in twisted lepton collisions}
\author{Ji-Yuan Liu}
\email{liujy@tjut.edu.cn}
\affiliation{Tianjin Key Laboratory of Quantum Optics and Intelligent Photonics, School of Physical Science and Technology, Tianjin University of Technology, Tianjin 300384, China}
\begin{abstract}
In twisted $e^-e^+\to\mu^-\mu^+$ annihilation, two incident momentum pairs can lead to the same measured muon momenta. Their relative phase controls the polarization of the virtual photon and hence the two-muon spin state. At fixed incident helicities, varying this phase can convert a Bell state into a separable state at finite intensity or reverse a mixed-axis spin correlation at unchanged concurrence and intensity. For a prescribed longitudinal Bell state, we derive the tight intensity bound at fixed minimum fidelity for incoherent paths with the same momentum probabilities and arbitrary separable spin preparations. Destructive interference cancels the transverse current while leaving a longitudinal component set by the transverse separation of the paths. When this momentum scale exceeds the electron mass, interference can enhance the yield at unit fidelity by factors of 215 and 322 in the two ideal geometries studied here. For narrow annular packets, the fidelity peak shifts quadratically with radial width. Following the peak cancels most of the spin amplitude orthogonal to the target and sharply reduces the coefficient of the quartic fidelity loss. With a 5\% radial width and an rms relative displacement of $0.05\,\mathrm{fm}$ along $y$, two six-dimensional acceptance bins retain fidelities of 0.996 and 0.925. The numerically integrated coherent probabilities are 11.04 and 5.93 times the respective conservative cell-based upper bounds for separable spin preparations dephased between two momentum half-planes.
\end{abstract}
\maketitle

\section{Introduction}
A maximally entangled muon pair can have parallel spins along the beam axis or antiparallel spins along that same axis. The two states have identical concurrence, yet a measurement of the longitudinal spin correlation distinguishes them. The individual spin correlations enter collider tests of Bell inequalities~\cite{Vortex23} and can be reconstructed from decay distributions, as proposed for $\tau$ pairs~\cite{Vortex22}. This distinction also matters for preparation. Given a set of spin correlations on specified axes, how efficiently can a scattering process produce the corresponding state?

For plane-wave $e^-e^+\to\mu^-\mu^+$, the finite-mass helicity amplitudes determine the concurrence for pure incident helicities~\cite{Vortex43} and the conditional mixed state for unpolarized beams~\cite{Vortex21}. Complementarity relations, entangled inputs, and the spectrum of the scattering map give further information about the dependence on the incoming spins~\cite{Vortex45,Vortex46,Vortex42,Vortex47}. Longitudinal beam polarization changes the statistical weights of the helicity channels in fermion-pair tomography~\cite{Vortex33}. For a vector interaction the angular dependence of the concurrence can be independent of these weights while the purity changes~\cite{Vortex39}. Transverse polarization supplies coherence between helicities, allowing the preparation of Bell pairs~\cite{Vortex32}. In hyperon production the polarization needed to generate entanglement also depends on the channel and production angle~\cite{Vortex133}.

A second way to control spin correlations is to change the relative phase of amplitudes leading to the same final momenta. In electron-impact ionization, for example, the balance between direct and exchange amplitudes determines the spin entanglement of the two outgoing electrons~\cite{Vortex134}. In a collision of distinguishable particles the incident beams themselves can supply the alternatives. Interference requires the alternatives to share the conserved total energy and momentum~\cite{Vortex136}. A pair of vortex beams meets this condition for a continuous range of total momenta.

The azimuthal phase of a vortex beam links its angular momentum to the phases of its plane-wave components. Electron diffraction can imprint this phase~\cite{Vortex01}, and for a relativistic electron the spinor rotates around the momentum cone~\cite{Vortex02}. Proposed routes to high-energy vortex particles include coherent postselection on the azimuth of a recoil particle~\cite{Vortex13} and conversion of a vortex photon into a lepton pair. Angular-momentum-resolved Breit--Wheeler amplitudes describe transfer between the photon and pair modes~\cite{Vortex26}. In a laser field, selecting an on-axis member of the pair can prepare an ultrarelativistic vortex lepton in the other arm~\cite{Vortex28}. In all-vortex nonlinear Compton scattering, Liao, Wang, and Wu resolved both the outgoing electron and the emitted photon in vortex modes. The photon spectrum depends on its orbital projection and on the laser polarization~\cite{Vortex29}. In nucleon--nucleon scattering, vortex incident states can suppress low partial waves through the projection of orbital angular momentum (OAM), thereby modifying spin-dependent observables without changing the underlying interaction~\cite{Vortex00}.

In a collision of two Bessel beams, transverse momentum conservation generally leaves two mirror-related pairs of incident momenta~\cite{Vortex05,Vortex34,Vortex08}. Their interference probes relative scattering phases~\cite{Vortex60}, including the Coulomb phase in elastic electron scattering~\cite{Vortex131}. Related sensitivity to phase is possible with shaped electron packets in bremsstrahlung~\cite{Vortex36}. In resonance production the two paths produce fringes in the total momentum and energy distributions~\cite{Vortex130}. Ivanov \textit{et al.} showed that equal helicity populations at fixed projections of total angular momentum (TAM) can produce a polarized vector meson~\cite{Vortex31,Vortex07}. Korchagin obtained the two-path helicity amplitudes for vortex $p\bar p\to\gamma^*\to\ell^-\ell^+$ and summed over the outgoing massless lepton spins in the form-factor observables~\cite{Vortex15}.

The measurement determines which alternatives interfere. A single incoming vortex can give correlations between two outgoing vortex modes~\cite{Vortex135}. In off-axis $e^-e^+\to\gamma\gamma$ with one vortex electron, projections onto two vortex photons sum amplitudes over the photon azimuths~\cite{Vortex41}. A similar sum over two transverse configurations produces fringes in backward Compton scattering with an incoming vortex photon and two outgoing vortex particles~\cite{Vortex83}. Here the detectors resolve both outgoing momenta without projecting onto vortex modes. The two incident paths then interfere in each component of the outgoing spin amplitude. A change in their relative phase can rotate the spin correlations even when it leaves the spin-summed intensity unchanged.

We study this effect in the complete two-muon density matrix. The longitudinal Bell state provides a sensitive test because an isolated, nearly axial electron--positron pair can supply a purely longitudinal current only at a cost set by the electron mass. The two mirror paths can cancel their large transverse currents while retaining a longitudinal component proportional to their transverse momentum separation. To quantify the resulting gain, we allow the incoherent beam to choose its spin polarization independently on each path and require the same minimum fidelity to the selected state.

For finite packets, the cancellation depends on the momentum accepted by the detector. Momentum fringes can survive integration over unobserved variables~\cite{Vortex132}, and the shape and offset of Laguerre--Gaussian packets can shift or split zeros in their overlap~\cite{Vortex17}. A minimum in the total count rate need not coincide with the maximum of a spin fidelity. We calculate how the latter moves with radial width, then compare accepted probabilities per incident pair and effective cross sections at equal integrated luminosity.

\section{Spin structure of lepton-pair production}\label{s:spin}
Write $Q=p_1+p_2=k_-+k_+$ for the total four-momentum, with negative charges first on each side, and $s=Q^2$. The energy of each particle and the lepton speeds in the pair rest frame are $E_*=\sqrt{s}/2$, $\beta_e=\sqrt{1-m_e^2/E_*^2}$, and $\beta_\mu=\sqrt{1-m_\mu^2/E_*^2}$, respectively. We consider the exclusive two-body process at Born order. Near threshold, final-state Coulomb exchange gives corrections of order $\alpha/\beta_\mu$ and requires resummation when $\beta_\mu$ is of order $\alpha$~\cite{Threshold}. Photon emission can also change the momentum reconstructed from the muon pair. Up to an overall phase, the single-photon amplitude for initial and final spin labels $a$ and $r$ is
\begin{align}
 \mathcal{M}_{r;a}&=\frac{e^2}{s}J_{\mathrm{in}}^{\nu}(a)J_{\mathrm{out},\nu}(r), \label{amp}\\
 J_{\mathrm{in}}^{\nu}&=\bar v(p_2)\gamma^\nu u(p_1),&
 J_{\mathrm{out}}^{\nu}&=\bar u(k_-)\gamma^\nu v(k_+).\nonumber
\end{align}
The Dirac equations give $Q\cdot J_{\mathrm{in}}=Q\cdot J_{\mathrm{out}}=0$. Both currents are purely spatial in the $Q$ rest frame. We reach this frame by a rotation-free boost from the laboratory. We define both canonical spins on the same Cartesian axes in this frame by boosting each rest spin along its outgoing momentum. This prescription identifies the spin spaces across a momentum bin. An additional rotation with the event plane would define a different bin observable~\cite{Vortex37,Vortex38}. The converse operation of tracing out spin to study momentum entanglement also depends on how spin states at different momenta are identified~\cite{Vortex137}.

Let $\nh$ and $\that$ point along the electron and the negative muon in this frame. The Pauli spinors $\chi$ and $\xi$ describe the physical electron and positron spins. The auxiliary spinor $\eta=-i\sigma_y\xi^*$ in the positron wave function has the opposite Bloch vector to $\xi$. Write $v_i=\eta^\dagger\sigma_i\chi$. With $\mathbf{j}$ the spatial production current and $\mathbf{d}$ the triplet vector after decay,
\begin{align}
 \mathbf{j}&=2E_* T_e\mathbf{v},& \mathbf{d}&=D\mathbf{j},\label{map}\\
 T_e&=\mathbf{1}-(1-m_e/E_*)\nh\nh^{\Trsp},\nonumber\\
 D&=\mathbf{1}-(1-m_\mu/E_*)\that\that^{\Trsp}.\nonumber
\end{align}
Production suppresses the component along the incident electron momentum by $m_e/E_*$, while decay suppresses the component along the outgoing muon momentum by $m_\mu/E_*$. The two directions need not coincide. Define the isometry $V$ with columns given by the entries of $\sigma_i i\sigma_y/\sqrt{2}$ in the canonical spin basis ordered as $(\uparrow\uparrow,\uparrow\downarrow,\downarrow\uparrow,\downarrow\downarrow)$. On the common canonical axes, Eq.~(\ref{amp}) gives the $4\times4$ spin matrix $-2e^2 V D T_e V^\dagger$. It annihilates the singlet. For a helicity eigenstate we rotate the incident spinor into its momentum direction and retain the rotation phase when summing paths.

For a mixture of currents with incident weights $\pi_a$, let $H=\sum_a\pi_a\mathbf{j}_a\mathbf{j}_a^\dagger$. The unnormalized spin matrix, reduced intensity, and conditional state (defined for $I>0$) are
\begin{equation}
\begin{aligned}
 R&=\frac{2e^4}{s}VDHD^{\Trsp}V^\dagger,\\
 I&=\Tr R,\qquad
 \rho=\frac{R}{I}.
\end{aligned}
\label{density}
\end{equation}
For a pure output the spin coefficient matrix is proportional to $(\mathbf{d}\cdot\vct{\sigma})i\sigma_y$. Its determinant gives the concurrence $C$ and negativity $\mathcal{N}$,
\begin{equation}
 C=\frac{\lvert\mathbf{d}\cdot\mathbf{d}\rvert}{\mathbf{d}^\dagger\mathbf{d}},
 \qquad \mathcal{N}=\frac{C}{2}. \label{pure}
\end{equation}
The numerator uses a complex bilinear product. A real direction up to phase gives a Bell state. Two real quadratures of equal length at right angles give zero concurrence. For a circular source, the anisotropy of $D$ alone can therefore entangle the outgoing spins.

Event-by-event density matrices can likewise be assembled from helicity amplitudes for general tree-level collider processes~\cite{Vortex25}. Here the coherent sum at each resolved momentum precedes that construction. For mixed states we use $C=\max(0,\lambda_1-\lambda_2-\lambda_3-\lambda_4)$, with $\lambda_i$ the decreasing square roots of the eigenvalues of $\rho S\rho^* S$, $S=\sigma_y\otimes\sigma_y$~\cite{Wootters}. We also use the negativity $\mathcal{N}=(\|\rho^{T_+}\|_1-1)/2$~\cite{Vidal}, where $T_+$ denotes the partial transpose over the positive-muon spin subsystem, purity $\Tr\rho^2$, and $T_{ij}=\Tr(\rho\,\sigma_i\otimes\sigma_j)$. For a real unit vector $\mathbf{g}$, the target state is $\ket{\Psi_g}=V\mathbf{g}$ with fidelity $F_g=\bra{\Psi_g}\rho\ket{\Psi_g}$. In particular,
\begin{equation}
 \tgt=\frac{1}{\sqrt{2}}\bigl(\ket{\uparrow\downarrow}+\ket{\downarrow\uparrow}\bigr).
 \label{target}
\end{equation}

A plane-wave calibration fixes the intensity convention. For a specified incident spin ensemble,
$\dd\sigma/\dd\Omega^*=(\beta_\mu/\beta_e)I/(64\pi^2 s)$. With $m_e=0.510999\,\mathrm{MeV}$, $m_\mu=105.6584\,\mathrm{MeV}$, and $\alpha^{-1}=137.036$, the forward unpolarized differential cross section at $\beta_\mu=0.1$ is $2.29853\times 10^{-5}\,\mathrm{mb/sr}$. The covariant spin trace and component amplitudes give the same result.

At finite masses, $D$ and $T_e$ are invertible: every pure triplet can be prepared by a suitable product of incident spinors (Appendix~\ref{app:spin}). The attainable intensity depends strongly on which triplet is selected. For an axial beam, $\lvert\zh\cdot\mathbf{j}\rvert\le 2m_e$, whereas a real transverse current can reach $2E_*$. We next examine how a coherent sum over incident directions changes this polarization dependence.

\section{Angular-momentum selection and coherent control}\label{s:control}
Take equal annular spectra of radius $\kappa$ around the laboratory $+z$ and $-z$ axes. The ideal Bessel state at fixed helicity $h_i=\pm 1/2$, longitudinal momentum, and $\kappa$ is a coherent integral of plane waves over $\dd\varphi_i/(2\pi)$. We use the rotating helicity spinors $R_z(\phi_1)R_y(\thetak)\chi_{h_1}$ and $R_z(\phi_2)R_y(\pi+\thetak)\chi_{h_2}$, with $\phi_1=\varphi_1$ and $\phi_2=\varphi_2+\pi$ measured from the respective reference meridians. Here $\varphi_i$ are laboratory azimuths and $\thetak$ is the laboratory cone half-angle. The two incident angular weights are $e^{im_1\phi_1}$ and $e^{-im_2\phi_2}$. A $2\pi$ rotation changes the sign of both the helicity spinor and its half-integer weight. Each $m_i$ is the projection of TAM along its own propagation axis. By a fixed-$m_i$ mixture we mean equal probabilities for the two helicities at that same projection. The momentum-diagonal spin density matrix is unpolarized. Within each helicity branch the azimuths remain coherent, and the spinor rotates with momentum. Holding the dominant paraxial orbital projection $\ell_i=m_i-h_i$ fixed instead changes $m_i$ between members of the mixture.

\begin{figure*}[!tbp]
\includegraphics[width=\textwidth]{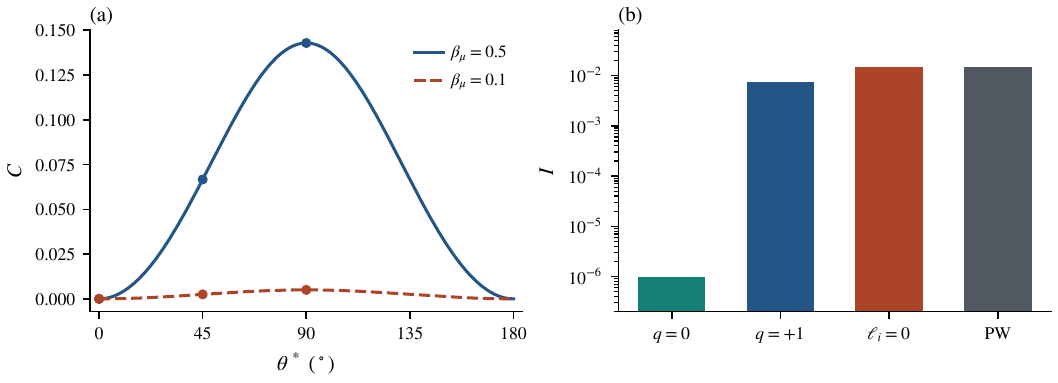}
\caption{\label{fig:axis}Spin selection at $K=0$. (a) Concurrence $C$ in the circular channel ($|\Delta m|=1$) versus the negative-muon scattering angle $\theta^*$. Lines give Eq.~(\ref{circular}); symbols are whole-ring spinor integrals at $\kappa/E_*=0.01$. The longitudinal channel ($q=0$) has $C=1$. (b) Reduced spin-summed intensity $I=\Tr R$ [Eq.~(\ref{density})] at $\beta_\mu=0.5$ and $\theta^*=90^\circ$ with equal incident helicity priors. The ring integral has unit angular weight; the two fixed-$m_i$ channels ($q=0,+1$), the fixed-orbital mixture ($\ell_i=0$), and the unpolarized plane-wave (PW) spin weight share the amplitude convention of Eq.~(\ref{amp}).}
\end{figure*}
\subsection{Selection on the common axis}
Let $K=\lvert\mathbf{Q}_\perp\rvert$ be the total transverse momentum of the pair. At $K=0$ the two rings coincide after reflection of the second momentum. Integration around the entire ring carries the factor $e^{i(m_1-m_2)\phi}$. A vector component along $\mathbf{e}_q$, with $\mathbf{e}_0=\zh$ and $\mathbf{e}_{\pm}=(\xh\pm i\yh)/\sqrt{2}$, rotates as $e^{-iq\phi}$. Only $q=\Delta m=m_1-m_2$ survives. This projection acts on each helicity amplitude before the classical spin average. All nonvanishing branches therefore feed the same photon polarization, so averaging their different intensities preserves a pure spin state. Channels with $\lvert\Delta m\rvert>1$ have zero intensity and no conditional state.

A longitudinal polarization gives $C_0=1$ for every outgoing direction. Its correlation axis is set by $D\zh$, which can tilt away from $z$. For $q=\pm 1$, Eq.~(\ref{pure}) and $D^2=\mathbf{1}-\beta_\mu^2\that\that^{\Trsp}$ give
\begin{equation}
 C_\pm=\frac{\beta_\mu^2\sin^2\theta^*}{2-\beta_\mu^2\sin^2\theta^*}.\label{circular}
\end{equation}
Here $\theta^*$ is the polar angle of the negative muon relative to the beam axis in the pair rest frame. With $a=E_*^2/m_\mu^2$, the right-hand side is $(a-1)\sin^2\theta^*/[a(1+\cos^2\theta^*)+\sin^2\theta^*]$. This is the plane-wave opposite-helicity angular function of Cervera-Lierta \textit{et al.}, Appendix A.1, Eq.~(18) of Ref.~\cite{Vortex43}. It also appears for vector couplings in Eq.~(5.17) of Ref.~\cite{Vortex39}. The fixed-$m_i$ preparation selects the polarization to which that function applies from an incident helicity mixture.

At $\beta_\mu=0.5$, $\kappa/E_*=0.01$, and $\theta^*=90^\circ$, the longitudinal and single circular channels give $C=1$ and $1/7$. Their reduced intensities differ by nearly four orders of magnitude [Fig.~\ref{fig:axis}]. For opposite incident helicities the selected longitudinal amplitude has magnitude $2E_*\sin\thetak$; for equal helicities it is $2m_e\cos\thetak$. A circular channel retains an opposite-helicity amplitude of order $E_*$ even at small cone angle. This accounts for the small longitudinal weight in Fig.~\ref{fig:axis}(b). At fixed $\ell_1=\ell_2=0$, different helicity pairs feed different $q$ and leave a mixed output.

For a smooth packet the on-axis selection rule also determines how the amplitude emerges away from the axis. A component with projection $q$ begins at order $K^{\lvert\Delta m-q\rvert}$ or higher. For the packets considered here with $\Delta m=\pm 2$, the linear transverse amplitude is nonzero. The yield in a small central disk grows as its radius to the fourth power.

\subsection{Two momentum pairs in the interior of the rings}
\begin{figure}[!htbp]
\centering\includegraphics[width=\columnwidth]{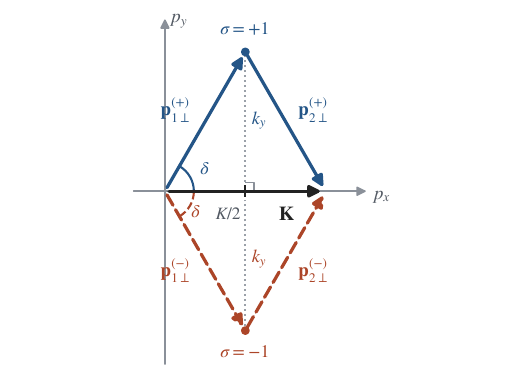}
\caption{\label{fig:geo}Two transverse momentum triangles at $K=\kappa$ ($\delta=60^\circ$). Solid blue and dashed red arrows show the mirror-related paths $\sigma=+1$ and $\sigma=-1$ with $\mathbf{p}_{1\perp}^{(\pm)}=(K/2,\pm k_y)$ and $\mathbf{p}_{2\perp}^{(\pm)}=(K/2,\mp k_y)$ summing to the common total transverse momentum $\mathbf{K}$.}
\end{figure}

At $\mathbf{K}=\mathbf{Q}_\perp=K\xh$, $0<K<2\kappa$, transverse momentum conservation leaves two triangles (Fig.~\ref{fig:geo}). Put $x=K/(2\kappa)$, $\delta=\arccos x$, and $k_y=\kappa\sin\delta=\kappa\sqrt{1-x^2}$. Here $k_y\ge 0$ denotes the magnitude of the transverse momentum component perpendicular to $\mathbf{K}$. For the solution labeled by $\sigma=\pm 1$, the transverse momenta are $\mathbf{p}_{1\perp}^{(\sigma)}=(K/2,\sigma k_y)$ and $\mathbf{p}_{2\perp}^{(\sigma)}=(K/2,-\sigma k_y)$. Both solutions have the same angular Jacobian $\lvert\mathbf{p}_{1\perp}\times\mathbf{p}_{2\perp}\rvert^{-1}=1/(Kk_y)$~\cite{Vortex05,Vortex15}. At $K=0$ the allowed azimuths form a ring, and at $2\kappa$ the two roots merge. The isolated-root Jacobian applies only in the interior. For equal laboratory beam energies and opposite longitudinal momenta, $s=4E_{\mathrm{lab}}^2-K^2$. The boost along $x$ leaves the two electron directions $(0,\pm\sin\thetae,\cos\thetae)$ in the pair rest frame, with
\begin{equation*}
 \sin\thetae=\frac{k_y}{\sqrt{E_*^2-m_e^2}}.
\end{equation*}
In what follows the central negative-muon direction is $\that=\xh$.

To isolate the phase common to the transverse components, write the auxiliary positron spinor at root $\sigma$ as $-R_z(\pi-\sigma\delta)R_y(\thetak)\chi_{h_2}$. The two transverse currents are identical in this convention. Their Pauli bilinears contain $R_z(\sigma\delta)\sigma_{x,y}R_z(\sigma\delta)=\sigma_{x,y}$. The time component is also even under reflection, so the transverse boost preserves this parity. The $z$ current contains a mirror-odd part. Translating the positron beam by $b_y$ contributes $e^{-ip_{2y}b_y}$ at each root. The phase of the negative root relative to the positive root is therefore
\begin{equation}
 \Phi=-2(m_1+m_2)\delta-2k_y b_y \pmod{2\pi}.\label{twophase}
\end{equation}
The sum of the axial projections enters because the root azimuths move in opposite directions. The difference on the common axis arises from a simultaneous rotation of both momenta. A spinor rephasing transfers phase to the corresponding angular weight and leaves the relative phase of the weighted currents unchanged.

At fixed $Q$ and incident helicities $h=(h_1,h_2)$, denote the two distinct incident momentum pairs ($\sigma=\pm 1$) by $\pathket{+}$ and $\pathket{-}$. The coherent state and the mixture obtained by erasing its relative phase are
\begin{equation}
\begin{aligned}
 \ket{\psi_{\mathrm{coh}}}&=\frac{1}{\sqrt{2}}\bigl(\pathket{+}+e^{i\Phi}\pathket{-}\bigr),\\
 \rho_{\mathrm{inc}}&=\frac{1}{2}\bigl(\pathket{+}\pathbra{+}+\pathket{-}\pathbra{-}\bigr).
\end{aligned}
\label{pathstates}
\end{equation}
Both have diagonal path probabilities $1/2$. The helicity mixture is a classical sum of the outputs of these preparations with incident weights $\pi_h$.
Write $\mathbf{j}_{\pm h}=\mathbf{j}_{Eh}\pm\mathbf{j}_{Oh}$ for the parts even and odd under path exchange. Only the odd part is constrained to lie along $z$. Up to a common overall phase, the effective coherent current at helicity pair $h$ is
\begin{equation}
 \mathbf{j}_{\mathrm{coh},h}
 =\sqrt{2}\left[
 \mathbf{j}_{Eh}\cos\frac{\Phi}{2}
 -i\mathbf{j}_{Oh}\sin\frac{\Phi}{2}
 \right].
 \label{parity}
\end{equation}
With incident angular measure $\dd\varphi_1\,\dd\varphi_2/(2\pi)^2$, integrating the transverse momentum delta function gives $1/[(2\pi)^2 K k_y]$ per root. Extracting the common factor $\sqrt{2}/[(2\pi)^2 K k_y]$ leaves the amplitude weights in Eq.~(\ref{pathstates}). If $M_{\pm h}$ are the two four-component output amplitudes, dephasing replaces their coherent outer product by $(M_{+h}M_{+h}^\dagger+M_{-h}M_{-h}^\dagger)/2$. Both intensities use this same reduced normalization. Restoring the common squared factor would multiply both by the same function of $K$ and $k_y$. An absolute probability also requires the radial and longitudinal profiles of normalized incident packets. At fixed axial projections and equal helicity priors, $\pi_h=1/4$. An analogous distinction between populations and coherence arises in visible neutrino decay, where the overlap of unobserved recoil states controls the interference of daughter states~\cite{Vortex109}.

\begin{figure}[!htbp]
\includegraphics[width=\columnwidth]{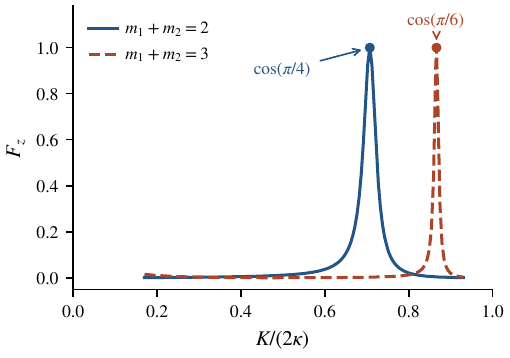}
\caption{\label{fig:momentum}Fixed-$m_i$ fidelity $F_z$ at zero offset and $m_2=1/2$. Both curves use $E_{\mathrm{lab}}=106.32334\,\mathrm{MeV}$, $\kappa=10.61907\,\mathrm{MeV}$, equal helicity priors, and $\that=\xh$. Markers and annotations locate the dark fringes at $K/(2\kappa)=\cos(\pi/4)$ and $\cos(\pi/6)$. The invariant mass varies along each curve.}
\end{figure}

At $\Phi=\pi$ all mirror-even components cancel. To evaluate the surviving component, put $Y=R_y(\thetak)$. In the helicity basis the longitudinal Pauli bilinear contains $R_z(\sigma\delta)\sigma_z R_z(\sigma\delta)$. Its odd part gives, in the reference-meridian convention,
\begin{equation}
 j_{Oh,z}=-c_h\sin\delta\,
 \chi_{h_2}^\dagger Y^\dagger\sigma_z Y\chi_{h_1},
 \label{odd}
\end{equation}
where $c_h=2E_{\mathrm{lab}}$ for opposite and $2m_e$ for equal helicities. Its magnitude is $2E_{\mathrm{lab}}k_y/\sqrt{E_{\mathrm{lab}}^2-m_e^2}$ for opposite helicities and $2m_e\sin\delta\cos\thetak$ for equal helicities. Since $D\zh=\zh$ here, all surviving branches produce $\tgt$. The fringe is dark only in the transverse current. The longitudinal component carries a finite rate. At $b_y=0$ and $m_1+m_2\ne0$ the selected momentum obeys $\delta=(2j+1)\pi/[2(m_1+m_2)]$ for integers $j$ in the physical interval. Figure~\ref{fig:momentum} shows the fidelity peak moving when the winding changes at fixed laboratory energy.

\begin{figure*}[!tbp]
\includegraphics[width=\textwidth]{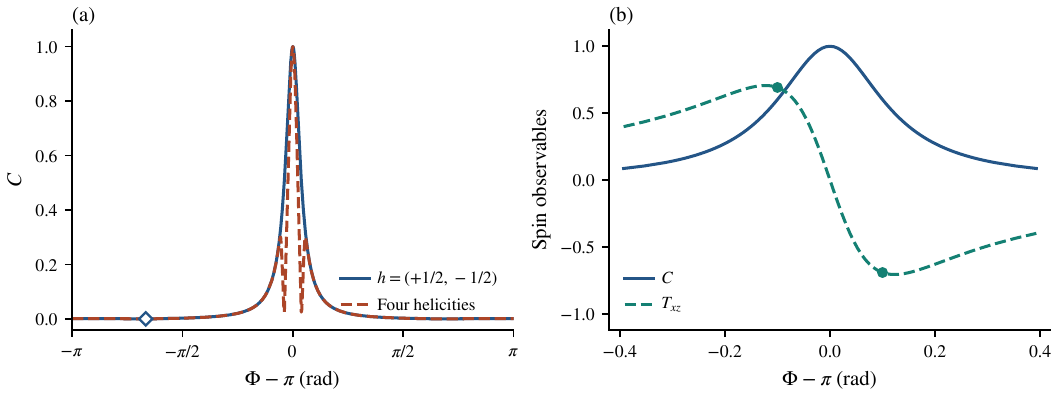}
\caption{\label{fig:phase}Displacement scan at fixed $K=\kappa$, $\beta_\mu=0.1$, $\kappa/E_*=0.1$, $\that=\xh$, and $(m_1,m_2)=(3/2,1/2)$, plotted versus $\Phi-\pi$ in both panels. (a) Concurrence $C$ for the single helicity branch $h=(+1/2,-1/2)$ (solid blue) and the equal-prior four-helicity mixture (dashed red). The open diamond marks the finite-intensity separable state at $\Phi-\pi=-2.09444\,\mathrm{rad}$. (b) Enlarged region around destructive transverse interference for the single branch, showing $C$ (solid blue) and $T_{xz}$ (dashed green). Circles indicate the equal-intensity pair at $\Phi-\pi=\mp 0.1\,\mathrm{rad}$ with opposite $T_{xz}$.}
\end{figure*}

At $x=1/2$, $E_{\mathrm{lab}}=106.32334\,\mathrm{MeV}$, and $\kappa=10.61907\,\mathrm{MeV}$, one can instead scan $\Phi$ by displacing the beams while leaving the final momenta unchanged. For $(m_1,m_2)=(3/2,1/2)$ the offset $b_y=-0.0569353\,\mathrm{MeV}^{-1}$ selects the dark fringe. Its helicity-averaged intensity is $1.26429\times 10^{-4}$, or $0.7555\%$ of the intensity after deleting the root cross terms. For the single opposite-helicity input $h=(+1/2,-1/2)$, the dark fringe gives a Bell pair. At the zero near $\Phi=1.04715\,\mathrm{rad}$ ($\Phi-\pi=-2.09444\,\mathrm{rad}$) the pair is separable because $\mathbf{d}\cdot\mathbf{d}$ vanishes at finite norm, with $I=0.0500777$. At $\Phi-\pi=\mp 0.1\,\mathrm{rad}$ the same preparation gives $C=0.60121$, $\mathcal{N}=0.30061$, and $I=4.1822\times 10^{-4}$ on both sides. The signs of $T_{xz}=\pm 0.69188$ distinguish them [Fig.~\ref{fig:phase}].

For a single helicity pair, a phase scan changes the conditional state only if the two spin amplitudes are nonproportional. With one twisted beam and one axial plane wave, fixing both final momenta selects a single incident azimuth. Its winding is an overall branch phase and cancels in $R$, as in the plane-wave resolved measurement of Ref.~\cite{Vortex44}. For a mixture, even a scalar interference factor can reweight the branches if it differs between helicities. Here the different mirror parities change the direction of the coherent vector. For the same offset as the fixed-$m_i$ dark point, a coherent $\ell_1=\ell_2=0$ helicity mixture gives $C=0$; tuning to its own dark fringe gives $C=0.999954$. Angular momentum sets the phase at a given geometry. A suitably phased coherent momentum superposition can implement the two-path mechanism without orbital winding.

\section{Coherence advantage for a specified spin state}\label{s:resource}
To assess the cost of preparing the longitudinal Bell state, we compare the dark fringe with the brightest incoherent preparation that meets the same fidelity requirement. We fix the path priors $w_+=w_-=1/2$, $Q$, $\that$, the common spin axes, and the minimum fidelity $F_z\ge f$. The coherent beam assigns probability $1/4$ to each helicity pair at the prescribed axial projections. The competing class keeps the two diagonal path weights in Eq.~(\ref{pathstates}), allows each path an independently chosen product of electron and positron spinors, and permits arbitrary classical mixtures of these choices. The diagonal spin blocks can therefore differ from those of the simple dephasing control. Classical probabilities are assigned before scattering. The total intensity $I$ counts all accepted spin outcomes, whereas $Z=\bra{\Psi_z}R\ket{\Psi_z}$ counts the target projection. Since $F_z=Z/I$, the single constraint on the ensemble is $Z-fI\ge 0$. A path or setting with fidelity below $f$ is allowed when others compensate it.

With $a=\pm$ labeling the paths, $L_a=DT_{e,a}$, and $P_z=\zh\zh^{\Trsp}$, the exact maximum for these incoherent preparations is
\begin{equation}
 I_{\mathrm{inc,max}}(f)=2e^4\inf_{\Lambda\ge 0}\sum_a w_a \Hopt(B_a),
 \label{dual}
\end{equation}
where
\begin{align*}
 B_a&=L_a^{\Trsp}[\mathbf{1}+\Lambda(P_z-f\mathbf{1})]L_a,\\
 \Hopt(B)&=\lambda_1(B)+\max[0,\lambda_2(B)].
\end{align*}
Here the eigenvalues $\lambda_i(B)$ of the real symmetric matrix $B$ are in decreasing order, and $\Lambda\ge 0$ is the Lagrange multiplier. The function $\Hopt(B)$ is the support function of physical product spinors. Its derivation and equality conditions are given in Appendix~\ref{app:spin}. The common multiplier enforces the fidelity of the observed mixture without conditioning on the unobserved path.

\begin{figure}[!htbp]
\includegraphics[width=\columnwidth]{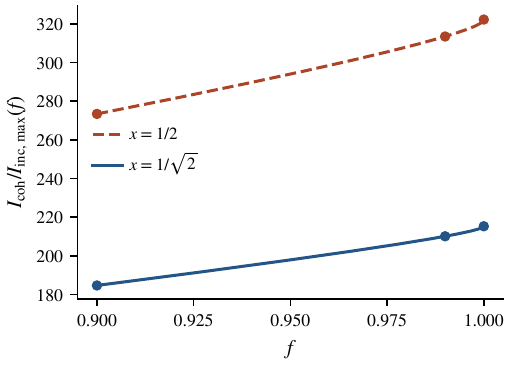}
\caption{\label{fig:bound}Intensity for a pure $\tgt$ at the transverse dark fringe divided by the maximum incoherent intensity at required fidelity $F_z\ge f$, for $x=1/\sqrt{2}$ ($b_y=0$) and $x=1/2$ ($b_y=-0.0569353\,\mathrm{MeV}^{-1}$). Both roots have prior $1/2$. Lines use Eqs.~(\ref{H}) and (\ref{oddweight}); symbols use direct spinor constructions at $f=0.90,0.99,1$.}
\end{figure}

For the two symmetric roots and $\that=\xh$, the high-fidelity branch simplifies. Put $r_e=m_e/E_*$ and $d_f=\cos\thetae\sqrt{f}-\sin\thetae\sqrt{1-f}$. For the two geometries in Fig.~\ref{fig:bound} and $0.90\le f\le 1$,
\begin{equation}
 \frac{I_{\mathrm{inc,max}}(f)}{2e^4}=H(f)
   =\frac{1}{1+(r_e^{-2}-1)d_f^2}. \label{H}
\end{equation}
The output directions which attain it are $\mathbf{w}_\pm=(0,\mp\sqrt{1-f},\sqrt{f})$. Taking the electron and auxiliary positron Pauli spinors aligned along $T_{e,\pm}^{-1}\mathbf{w}_\pm$ realizes each direction at its maximum intensity. The opposite tilts minimize the projection onto each path's electron momentum, along which the current is suppressed by the electron mass. At $f=1$ each path must produce the same spin ray. Writing $p_z$ for the magnitude of the incident longitudinal momentum, we obtain $H(1)=(1+p_z^2/m_e^2)^{-1}$. For the coherent fixed-$m_i$ mixture Eq.~(\ref{parity}) instead gives
\begin{equation}
 \frac{I_{\mathrm{coh}}(\pi)}{2e^4}
    =(1-x^2)\frac{\kappa^2+m_e^2}{E_*^2}. \label{oddweight}
\end{equation}
Taking the ratio of Eqs.~(\ref{oddweight}) and (\ref{H}) at $f=1$ gives the exact endpoint ratio $(1-x^2)(1+\kappa^2/m_e^2)(p_z^2+m_e^2)/E_*^2$. For a narrow cone, $p_z\simeq E_*$; when $\kappa\gg m_e$, the leading scale is $k_y^2/m_e^2$, with $k_y=\kappa\sqrt{1-x^2}$. A tilted path alone can have a sizable $z$ projection from a current perpendicular to $\nh$. Such a current also carries a transverse component. To eliminate that component on the same path requires a current along $\nh$, limited by $2m_e$. Interference instead eliminates the common transverse component between paths. The opposite-helicity terms in Eq.~(\ref{odd}) then supply the $k_y$ scale without this penalty. For the two geometries below, $E_*\sin\thetae/m_e=14.69$ and $18.00$, respectively. Their squares set the scale of the intensity gains.

For the zero-offset geometry $x=1/\sqrt{2}$ the coherent intensity is $8.44971\times 10^{-5}$; for the displaced one at $x=1/2$ it is $1.26429\times 10^{-4}$. Each is compared at its own invariant mass, with the same incident longitudinal momentum magnitude $p_z$ in both geometries. The exact-target incoherent intensity is $3.92389\times 10^{-7}$ in both. Thus the intensity ratios at $f=1$ are $215.34$ and $322.20$. At $f=0.90$ the ratios are still $184.74$ and $273.42$. Removing coherence while retaining the original four helicity priors increases the total intensity but gives $F_z=0.00253$ and $0.00378$, respectively.

The choice of target is decisive. Consider a Bell pair with no prescribed correlation axis. Prepare the physical spins along $+x$ for the electron and $-x$ for the positron in the pair frame. On both incident paths $\mathbf{v}=\xh$, $T_e\xh=\xh$, and $D\xh=(m_\mu/E_*)\xh$. Both paths produce the same pure $\ket{\Psi_x}=(\ket{\uparrow\uparrow}-\ket{\downarrow\downarrow})/\sqrt{2}$ up to phase, so their incoherent mixture remains pure. A single pair of axial plane waves at the matched $s$ does the same. Each comparator has $C=1$, $F_z=0$, and $I/(2e^4)=1-\beta_\mu^2$. Its intensity exceeds the coherent dark intensity by factors of $197.54$ and $131.70$. The correlation tensors are $\diag(-1,1,1)$ for $\ket{\Psi_x}$ and $\diag(1,1,-1)$ for $\tgt$. A common rotation can interchange the axes, but implementing that rotation on the prepared output changes the task that led to Eq.~(\ref{dual}).

\section{Finite packets and accepted spin states}\label{s:packet}
The common geometric factor removed in Sec.~\ref{s:control} varies across a momentum bin. An absolute yield therefore requires the overlap of the incident packets. We first sum the incident packet amplitudes at each final momentum and then integrate the resulting spin matrix over the bin. We take two unit-normalized annular packets with radial and longitudinal rms momentum widths $\sigma_r,\sigma_z$. With $\dd\Pi_p=\dd^3 p/[(2\pi)^3 2E_p]$ and $f_i$ their scalar profiles, the current in branch $h$ is
\begin{align}
 \mathcal{J}_h^\nu(Q,b_y)={}&(2\pi)^4\int \dd\Pi_1\,\dd\Pi_2\,
       \delta^4(p_1+p_2-Q)\nonumber\\
 &\times f_1 f_2\,e^{i(m_1\phi_1-m_2\phi_2)-ip_{2y}b_y}
          J^\nu_{\mathrm{in},h}. \label{convolution}
\end{align}
Yang and Ivanov convolved two normalized paraxial Laguerre--Gaussian packets in the impulse approximation to isolate the effect of the packet shape at constant plane-wave amplitude. At finite impact parameter their transverse-momentum distribution can develop fringes and split vortex zeros~\cite{Vortex17}. In nonforward scattering, finite transverse packets also allow orbital helicity to be defined about the outgoing axis~\cite{Vortex06}. Here Eq.~(\ref{convolution}) retains the momentum-dependent Dirac current for each helicity in finite annular packets. The relative weights and phases of its components, together with the massive decay map, determine the spin fidelity.

For the absolute probability we retain the overlap of the two normalized incident states in Eq.~(\ref{convolution}) and use the scattering normalization of Refs.~\cite{Vortex12,Vortex35,Vortex27}. Appendix~\ref{app:packet} specifies the profiles, allowed domain, and Jacobian. Boosting the current to the $Q$ rest frame gives the spin amplitude $A_h=(\sqrt{2}\,e^2/\sqrt{s})VD\mathbf{j}_h^{\,\mathrm{pkt}}$, where $\mathbf{j}_h^{\,\mathrm{pkt}}$ is the spatial part of the boosted packet current. The density with respect to $\dd s\,\dd Q_z\,\dd^2 Q_\perp\,\dd\Omega^*$ is
\begin{equation}
 R_s=\frac{\beta_\mu}{32\pi^2(2Q^0)(2\pi)^4}
          \sum_h\pi_h\, A_h A_h^\dagger. \label{rs}
\end{equation}
Define the ensemble-averaged matrix in a six-dimensional bin $\bin$ by
\begin{align}
 R_{\bin}&=\int_{\bin} \dd\mu\,\langle R_s(Q,b_y)\rangle_b,\qquad P_{\bin}=\Tr R_{\bin},\label{measure}\\
 \dd\mu&=2Q^0 K\,\dd Q^0\,\dd Q_z\,\dd K\,\dd\phi_K\,\lvert\dd\cos\theta^*\rvert\,\dd\phi^*.\nonumber
\end{align}
The brackets average over the relative displacement $b_y$. Each momentum contributes in proportion to its intensity, so the bin fidelity is the ratio of the integrated target and total probabilities. We then form $\rho_{\bin}=R_{\bin}/P_{\bin}$ and evaluate its entanglement. In particular, $P_{\bin}$ with unit efficiency is the probability per incident pair. For a physical dephasing control we split the incident electron packet at the fixed laboratory plane $p_{1y}=0$, randomize the phase between the halves, and retain coherence inside each half. This plane stays fixed as $\phi_K$ varies. In the limit of two isolated roots on opposite sides of this plane the split removes the cross term of Eq.~(\ref{pathstates}). At finite width each sector still contains a continuum of interfering momenta.

\begin{figure*}[!tbp]
\includegraphics[width=\textwidth]{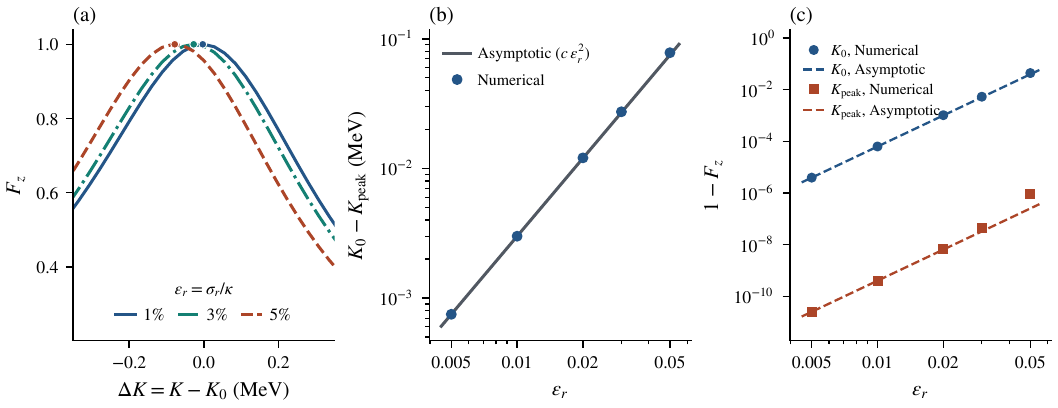}
\caption{\label{fig:packet}Coherent broadening and recovery of the longitudinal Bell state at zero offset. (a) Fidelity $F_z$ versus $\Delta K=K-K_0$ for three relative radial widths $\epsr=\sigma_r/\kappa=1\%,3\%,5\%$, with color-matched circles marking the peak locations. (b) Numerical peak shifts $K_0-K_{\mathrm{peak}}$ (circles) compared with the analytic quadratic scaling $c\,\epsr^2$ ($c=29.9596\,\mathrm{MeV}$, solid line). (c) Infidelity $1-F_z$ calculated from the orthogonal amplitude norm at the ideal center $K_0$ and at the shifted peak $K_{\mathrm{peak}}$ (numerical symbols), compared with the leading quartic asymptotics [Eqs.~(\ref{leak}) and (\ref{compensate}), dashed lines]. Incident momenta, longitudinal width, and spin axes are fixed as in Sec.~\ref{s:packet}.}
\end{figure*}
\subsection{Displacement of the fidelity peak}
Keep $Q^0=2E_{\mathrm{lab}}$, $Q_z=0$, $\mathbf{K}=K\xh$, and $\that=\xh$. Center the packets at $\kappa=10.61907\,\mathrm{MeV}$ and $\lvert p_z\rvert=p_{z,0}=105.79049\,\mathrm{MeV}$ with $\sigma_z=0.01 p_{z,0}$. At zero displacement, $(m_1,m_2)=(3/2,1/2)$ gives the ideal dark point $K_0=\sqrt{2}\,\kappa=15.01763\,\mathrm{MeV}$. First consider a symmetric acceptance half-width $\delta_K$ at fixed incident packet. Write $I_K=\Tr(2Q^0 K R_s)$ and $Z_K=\bra{\Psi_z}2Q^0 K R_s\ket{\Psi_z}$. Integrating their Taylor series symmetrically about the center $K_c$ gives
\begin{align}
 p_{\delta_K}&=2I_c\,\delta_K+\bigO(\delta_K^3),\nonumber\\
 F_{\delta_K}&=F_c-\frac{F_c I_c''-Z_c''}{6I_c}\delta_K^2+\bigO(\delta_K^4).\label{window}
\end{align}
Here $I_c$ and $Z_c$ denote the values at $K_c$, $F_c=Z_c/I_c$, and primes denote derivatives with respect to $K$. The integrated quantity $p_{\delta_K}$ is still a density in the remaining variables $Q^0,Q_z,\phi_K,\Omega^*$ (the last represents two angles). For $\sigma_r=0.01\kappa$ and $K_c=K_0$, $F_c=0.99993667$ and the quadratic loss coefficient is $2.34577\,\mathrm{MeV}^{-2}$. A wider acceptance mixes nearby states at the probability level.

Increasing the incident radial width acts at the amplitude level. Define
\begin{equation*}
 \Delta K=K-K_0,\qquad \epsr=\frac{\sigma_r}{\kappa}.
\end{equation*}
After division by the common packet normalization, stack the four spin amplitudes with weights $\sqrt{\pi_h}$ into $\mathcal{A}$. Project the final spin index orthogonally to $\tgt$ with $\Pi_\perp$. The stack places different incident helicities in orthogonal blocks, so that $\|\Pi_\perp\mathcal{A}\|^2/\|\mathcal{A}\|^2=1-F_z$. At the ideal fringe the projected amplitude vanishes. For sufficiently narrow packets the integration lies inside the triangle domain, and each symmetric radial envelope removes the terms odd in its radial deviation. Thus
\begin{equation}
 \Pi_\perp\mathcal{A}=\mathbf{a}_K\Delta K+\mathbf{a}_r\epsr^2+
     \bigO(\Delta K^2,\Delta K\epsr^2,\epsr^4).\label{leak}
\end{equation}
Here $\mathbf{a}_K$ is the derivative with respect to $K$ of the projected zero-width kernel at fixed $Q^0$. If $\mathcal{K}$ is the smooth integrand after factoring out the radial envelopes, $\mathbf{a}_r$ is proportional to $\left.\Pi_\perp(\partial_{r_1}^2+\partial_{r_2}^2)\mathcal{K}\right|_0$ evaluated at $r_1=r_2=\kappa$ and $K=K_0$ after differentiation at fixed $Q^0$, with the \emph{amplitude} second moment [Appendix~\ref{app:packet}]. Writing $N_0=\|\mathcal{A}_0\|^2$, the lost fidelity at $K_0$ is $\|\mathbf{a}_r\|^2\epsr^4/N_0$ to leading order. To locate the fidelity maximum, we minimize the norm in Eq.~(\ref{leak}) over real $\Delta K$, which gives
\begin{equation}
\begin{aligned}
 K_{\mathrm{peak}}-K_0&=-c\epsr^2+\bigO(\epsr^4),\\
 c&=\frac{\ReOp\langle\mathbf{a}_K,\mathbf{a}_r\rangle}{\|\mathbf{a}_K\|^2},\\
 1-F_z(K_{\mathrm{peak}})&=\frac{\|\mathbf{a}_r-c\mathbf{a}_K\|^2}{N_0}\epsr^4+\bigO(\epsr^6).
\end{aligned}
\label{compensate}
\end{equation}
Radial broadening changes the angles of the two momentum triangles and hence the balance between the even and odd currents. Moving the selected $K$ changes that same balance. Because the shift is real, it can remove only the projection of $\mathbf{a}_r$ along $\mathbf{a}_K$ in the real inner product. Here these vectors are nearly parallel. The residual component sets the quartic loss at the shifted peak. A change of the total norm first affects this loss at sixth order.

The kernel derivatives give $\|\mathbf{a}_r\|^2/N_0=6297.53$, $c=29.9596\,\mathrm{MeV}$, and $\|\mathbf{a}_r-c\mathbf{a}_K\|^2/N_0=0.040437$. The peak retains $6.42\times 10^{-6}$ of the original quartic coefficient. Direct packet integrals down to $\epsr=0.00125$ reproduce all three coefficients on extrapolation. Figure~\ref{fig:packet} shows where higher orders become visible. At $\epsr=0.05$ the leading term predicts a peak loss of $2.53\times10^{-7}$. In the full integral the ideal-center fidelity has fallen to $0.95614$, but at $K_{\mathrm{peak}}=14.93958\,\mathrm{MeV}$ it reaches $0.99999910$. The total intensity reaches its minimum at a $K$ value $0.01193\,\mathrm{MeV}$ above the fidelity peak. Centering the detector on the count minimum would therefore miss the point of highest target fidelity.

\subsection{Displacement noise, acceptance and luminosity}
\begin{figure}[!htbp]
\includegraphics[width=\columnwidth]{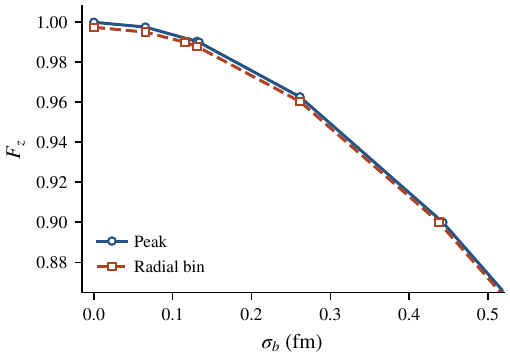}
\caption{\label{fig:jitter}Gaussian relative displacement average along $y$ for a $5\%$ packet ($\epsr=0.05$) at the recentered peak and in the symmetric radial bin of half-width $0.031984\,\mathrm{MeV}$. Other kinematics are held at the central values. Symbols are packet integrals, including the solutions at $F_z=0.99$ and $0.90$; lines connect the calculated points.}
\end{figure}

In each encounter take $b_y$ from a zero-mean Gaussian of variance $\sigma_b^2$, with $b_x=0$ and no timing jitter. Averaging over encounters, the ideal cross term is multiplied by $\exp[-(2k_y\sigma_b)^2/2]$. In a packet each pair of nodes instead carries $\exp[-(p_{2y}-p'_{2y})^2\sigma_b^2/2]$. The leading noise effect is quadratic in $\sigma_b$ and restores transverse intensity. It persists when the acceptance is centered on the shifted peak. Figure~\ref{fig:jitter} shows the effect on a 5\% packet. The fidelity falls to $F_z=0.99$ at $\sigma_b=0.1335\,\mathrm{fm}$ at the peak or $0.1156\,\mathrm{fm}$ in a radial bin of half-width $0.031984\,\mathrm{MeV}$. The spreads quoted here use $\hbar c=197.32698\,\mathrm{MeV\,fm}$. In vortex M{\o}ller scattering a transverse offset can instead reveal the incident phase gradient through a shift in the detected total momentum~\cite{Vortex16}. Our observable is the target-spin projection at a specified pair momentum.

For joint acceptance we center on $(Q^0,Q_z,K,\phi_K,\theta^*,\phi^*)=(2E_{\mathrm{lab}},0,K_{\mathrm{peak}},0,90^\circ,0)$ at $\epsr=0.05$ and $\sigma_b=0.05\,\mathrm{fm}$. The narrow bin has half-widths of $0.20,0.50,0.031984\,\mathrm{MeV}$ in the first three coordinates and $5^\circ$ in each angle. The wide bin uses $0.50,1.00,0.18\,\mathrm{MeV}$ and $15^\circ$. Its coherent probability is about 744 times larger, while $F_z$ falls from $0.9960$ to $0.9246$ (Table~\ref{tab:bins}). The coherent concurrences are $0.99209$ and $0.84918$. An independent Cartesian integration with increased quadrature order gives $P_{\bin}=2.96483\times 10^{-21}$ and $2.20475\times 10^{-18}$. The relative changes from the reference quadrature are $7.7\times10^{-7}$ and $8.1\times10^{-5}$, respectively. We use one common reference quadrature for Table~\ref{tab:bins} and the ratios below.
\begin{table*}[!tbp]
\caption{\label{tab:bins}Accepted probability per normalized pair and effective cross section for two six-dimensional bins. The coherent fixed-$m_i$ beam retains interference across the electron's laboratory half-planes. Dephasing preserves the incident spin mixture. The last two preparations in each bin use realizable mixtures of separable polarization textures within the dephased class, chosen to meet either the threshold or the coherent fidelity as a minimum. Luminosity is evaluated in the axial crossing approximation.}
\begin{ruledtabular}
\begin{tabular}{llcccc}
Bin & Preparation & $F_z$ & $P_{\bin}$ & $\overline{\mathcal{L}}_z\;(\mathrm{MeV}^2)$ & $\sigma_{\bin}^{\mathrm{eff}}\;(\mathrm{mb})$\\ \hline
Narrow & Coherent (fixed $m_i$) & 0.99604 & \(2.965\times 10^{-21}\) & 0.28315 & \(4.077\times 10^{-15}\)\\
 & Original, dephased & 0.00253 & \(5.855\times 10^{-19}\) & 0.27668 & \(8.239\times 10^{-13}\)\\
 & Polarized, threshold & 0.99000 & \(1.420\times 10^{-23}\) & 0.30961 & \(1.785\times 10^{-17}\)\\
 & Polarized, matched & 0.99604 & \(1.404\times 10^{-23}\) & 0.30961 & \(1.765\times 10^{-17}\)\\[5pt]
Wide & Coherent (fixed $m_i$) & 0.92459 & \(2.205\times 10^{-18}\) & 0.28315 & \(3.032\times 10^{-12}\)\\
 & Original, dephased & 0.00253 & \(4.044\times 10^{-16}\) & 0.27668 & \(5.691\times 10^{-10}\)\\
 & Polarized, threshold & 0.90000 & \(1.115\times 10^{-20}\) & 0.30961 & \(1.402\times 10^{-14}\)\\
 & Polarized, matched & 0.92459 & \(1.078\times 10^{-20}\) & 0.30961 & \(1.356\times 10^{-14}\)\\

\end{tabular}
\end{ruledtabular}
\end{table*}

\begin{figure*}[!tbp]
\centering\includegraphics[width=\textwidth]{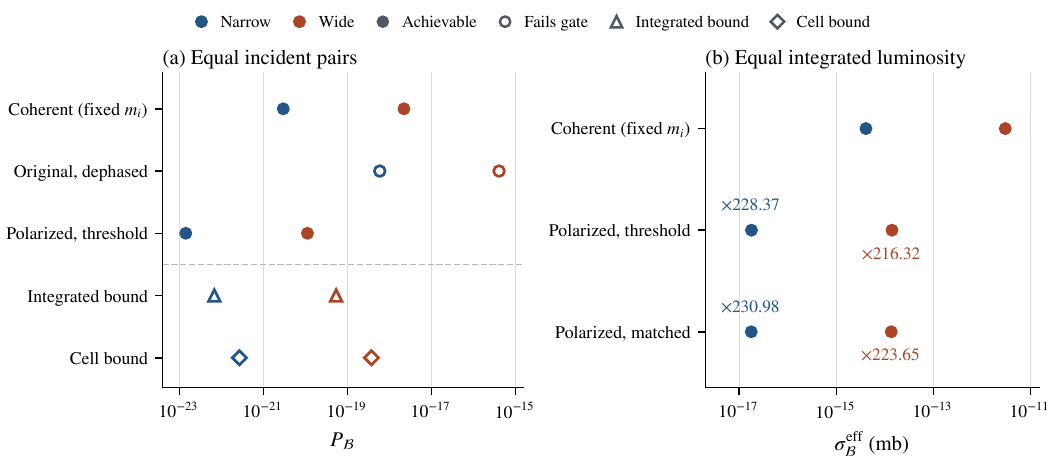}
\caption{\label{fig:resources}Finite-packet preparation of $\tgt$ at $\epsr=0.05$ and $\sigma_b=0.05\,\mathrm{fm}$ along $y$. Blue and red denote the Narrow and Wide bins of Table~\ref{tab:bins}, with respective fidelity thresholds $0.99$ and $0.90$. (a) Accepted probability $P_{\bin}$ per incident pair. Filled circles mark achievable preparations meeting the fidelity gate. The coherent beam attains $F_z=0.99604$ and $0.92459$, and the polarized mixtures attain their thresholds. Open circles mark the original dephased control, which fails both gates ($F_z=0.00253$). Below the dashed divider, open triangles and open diamonds denote the integrated upper bound and the conservative $512\times 512$ cell bound over all admissible dephased product-spin preparations. (b) Effective cross sections $\sigma_{\bin}^{\mathrm{eff}}$ for the coherent beam and the threshold and fidelity-matched mixtures. Annotations give the coherent-to-polarized cross-section ratios at equal integrated luminosity.}
\end{figure*}

For the dephased beams we keep the scalar momentum distributions fixed. Each leg may choose its spinor as a function of its own momentum, and the two beams may share a classical random setting. To bound the yield of this entire class, choose a real unit vector $\hat{\mathbf{a}}$ along the nominal electron root for its sector. The Pauli operator norm in Eq.~(\ref{map}) gives
\begin{equation}
 \lvert\hat{\mathbf{a}}\cdot\mathbf{j}\rvert
 \le 2\sqrt{m_e^2+\lvert\hat{\mathbf{a}}\times\mathbf{p}_1^*\rvert^2}. \label{nodebound}
\end{equation}
The finite angular spread weakens the mass suppression through the component of the pair-frame electron momentum $\mathbf{p}_1^*$ transverse to $\hat{\mathbf{a}}$. Integrating this positive envelope and imposing fidelity only on the complete bin gives the probability upper bound $U_{\bin}(f)$ in Appendix~\ref{app:bounds}. Numerical integration yields $U_{\bin}=6.768\times 10^{-23}$ and $5.357\times 10^{-20}$ at $f=0.99$ and $0.90$, or coherent-to-bound ratios $43.81$ and $41.16$. Bounding the integrand over whole cells gives looser denominator bounds $2.686\times 10^{-22}$ and $3.716\times 10^{-19}$. Dividing the numerically integrated coherent probabilities by these cell bounds gives ratios of $11.04$ and $5.93$ [Fig.~\ref{fig:resources}(a)]. The cell construction bounds the denominator. The coherent numerator comes from numerical quadrature in both comparisons. Appendix~\ref{app:bounds} explains why the finite-packet envelope can exceed the achievable probability.

An equal number of incident pairs need not give equal overlap luminosity~\cite{Vortex35}. We also compare fixed physical preparations at equal integrated longitudinal crossing luminosity $\overline{\mathcal{L}}_z$, reconstructing the transverse Dirac density and current of each packet (Appendix~\ref{app:bounds}). For a fixed classical mixture the accepted effective cross section is $\sigma_{\bin}^{\mathrm{eff}}=P_{\bin}/\overline{\mathcal{L}}_z$, with numerator and denominator averaged over the same incident probabilities. Table~\ref{tab:bins} gives both the overlap luminosity and the accepted probability for each preparation. For equal incident-pair counts the coherent beam gives $208.85$ and $197.84$ times the accepted probabilities of the two threshold mixtures. At equal luminosity these ratios are $228.37$ and $216.32$. For the two matched mixtures, whose fidelities meet or exceed the coherent values, the ratios are $230.98$ and $223.65$. These equal-luminosity ratios compare the realizable preparations in Fig.~\ref{fig:resources}(b). An optimum over all admissible preparations would also depend on how the spin texture changes the beam overlap.

\FloatBarrier
\section{Conclusions}
The muon spins reveal how the incident beams select the polarization of the virtual photon. On the common axis the azimuthal integral selects a single polarization of the virtual photon. Even an equal mixture of incident helicities can then produce a pure state. Away from the axis, two incident momentum pairs contribute to the same event. The angular weights and the beam displacement set their relative phase. The transverse current is even under reflection, while the longitudinal current has an odd component. Varying the phase thus changes the polarization. This distinction explains why a superposition without orbital winding can implement the same local interference mechanism.

The resulting change in the spin state can be invisible in both the event rate and the concurrence. Two phase settings on opposite sides of a dark fringe have equal intensity and concurrence but opposite $T_{xz}$. A wider phase scan at the same incident helicities connects a Bell state to a separable state at finite intensity. The correlation tensor consequently carries information about the incident coherence that would be lost in a measurement of the degree of entanglement alone.

Specifying the correlation axes also changes the cost of preparing a Bell pair. For $\tgt$, each incoherent path must suppress its transverse output as the required fidelity approaches unity. The tight bound quantifies the resulting electron-mass penalty even when each path has its own optimized spin preparation. At a transverse dark fringe the two amplitudes cancel that output collectively and retain a longitudinal current of order $k_y$ in the regime $\kappa\gg m_e$. The intensity gains of 215 and 322 follow from this change of scale. A transverse Bell state, by contrast, is bright even for plane waves.

With finite radial width the spin components no longer cancel at precisely the same momentum. The leading change of the unwanted amplitude lies almost along the direction generated by moving the acceptance center. Following the fidelity maximum therefore suppresses the coefficient of the quartic loss, whereas following the count minimum misses the optimum. This compensation acts within a coherent packet. The averaging over relative displacements along $y$ and over resolved final momenta acts on probabilities and leaves a separate loss.

The wider of the two six-dimensional bins accepts about 744 times as many coherent events at a fidelity of 0.925, compared with 0.996 in the narrower bin. In both bins the calculated probabilities exceed even the conservative bounds for the dephased beams at the corresponding fidelity thresholds. Accounting for beam overlap also favors the coherent beam in the explicit polarized examples at equal luminosity. These comparisons identify the useful feature of the incident coherence for spin preparation. It concentrates yield in a specified correlation pattern that is costly to produce with independent momentum paths.

\par\medskip\noindent\textit{Disclosure.}\enspace\tooldisclosure\par
\InputIfFileExists{prd-statements.tex}{}{}

\appendix
\section{Product spinors and the tight incoherent bound}\label{app:spin}
For a fermion of mass $m_f$ and momentum $\mathbf{p}$, take $u=(a\chi,(\vct{\sigma}\cdot\mathbf{p})\chi/a)^{\Trsp}$ and $v=((\vct{\sigma}\cdot\mathbf{p})\eta/a,a\eta)^{\Trsp}$ in block notation, $a=\sqrt{E+m_f}$. In the back-to-back pair, $\bar v\gamma^i u$ contains $a^2\sigma_i-(\vct{\sigma}\cdot\mathbf{p})\sigma_i(\vct{\sigma}\cdot\mathbf{p})/a^2$. The Pauli identity reduces this to $2E\sigma_i-2p_i(\mathbf{p}\cdot\vct{\sigma})/(E+m_f)$, giving $T_e$ in Eq.~(\ref{map}). Conjugating the corresponding outgoing current and contracting gives $D$ and the symmetric spin matrix $(\mathbf{d}\cdot\vct{\sigma})i\sigma_y$. Its Frobenius norm squared is $2\|\mathbf{d}\|^2$ and its determinant is $-\mathbf{d}\cdot\mathbf{d}$, which proves Eq.~(\ref{pure}). Across 15 plane-wave benchmarks, the largest absolute difference between corresponding elements of the Dirac and Pauli amplitude matrices is below $2.12\times 10^{-15}$.

For normalized product spinors form $X=\chi\eta^\dagger=(a_0\mathbf{1}+\mathbf{v}\cdot\vct{\sigma})/2$. The conditions $\det X=0$ and $\Tr XX^\dagger=1$ give
\begin{equation}
 a_0^2=\mathbf{v}\cdot\mathbf{v},\qquad
 \|\mathbf{v}\|^2+\lvert\mathbf{v}\cdot\mathbf{v}\rvert=2.\label{ray}
\end{equation}
Conversely a vector satisfying the second condition gives such an $X$ by the first. Its one nonzero singular value is unity, and its two singular vectors supply the required incident spinors. To produce current along a unit complex ray $\mathbf{w}$ take $\mathbf{u}=T_e^{-1}\mathbf{w}$ and rescale it by Eq.~(\ref{ray}). The maximum allowed current magnitude is exactly
\begin{equation}
 J_{\mathrm{max}}(\mathbf{w})=2E_*\sqrt{\frac{2}{\|\mathbf{u}\|^2+\lvert\mathbf{u}\cdot\mathbf{u}\rvert}}.
\end{equation}
To reach a specified triplet first apply $D^{-1}$ to its vector and normalize the resulting ray. This proves reachability for $m_e,m_\mu>0$ and gives the longitudinal cost. With $m_e=0$ the inverse fails and the single-root current has no component along the incident momentum.

After an overall phase choice any $\mathbf{v}$ in Eq.~(\ref{ray}) has the form $\mathbf{e}+i q\mathbf{f}$, where $\mathbf{e},\mathbf{f}$ are real orthogonal unit vectors and $0\le q\le 1$. Hence $\mathbf{v}^\dagger B\mathbf{v}=\mathbf{e}^{\Trsp}B\mathbf{e}+q^2\mathbf{f}^{\Trsp}B\mathbf{f}$. Extremizing over $q$ gives either the largest eigenvalue or the sum of the two largest. This proves the support formula $\Hopt(B)$ in Eq.~(\ref{dual}) and supplies the maximizing spinors by the factorization of $X$. Let $W=\|L_a\mathbf{v}\|^2$, $Z=\lvert(\zh^{\Trsp}L_a)\mathbf{v}\rvert^2$ in units of $2e^4$. A classical mixture on each root gives the convex hull of its $(W,Z)$ points. The weighted sum of the two compact hulls has support $\sum_a w_a \Hopt(B_a)$ in the direction $W+\Lambda(Z-fW)$. For $f<1$ the exact-target ray provides a strictly feasible point, so a supporting line at the constrained maximum gives equality with the dual infimum. For a positive optimal multiplier the constraint is active. If the optimum lies on a face, a mixture of its extreme preparations then gives zero total slack. A zero multiplier allows excess fidelity. At $f=1$, positivity of the orthogonal intensity imposes zero leakage separately on every contributing state. Equivalently, as $\Lambda\to\infty$ the maximizing leakage $W-Z$ tends to zero since $W$ is bounded and an exact target is feasible. Compactness puts every limit point on the target ray, proving equality of the infimum also at the endpoint.

For the high-fidelity branch used here, the explicit spinors of Sec.~\ref{s:resource} give $W=H(f)$ and $Z=fH(f)$ on each root. To see saturation directly, set $\Lambda=-H'(f)/H(f)$. Substitution into the $yz$ block of Eq.~(\ref{dual}) shows that the vector parallel to $T_{e,a}^{-1}\mathbf{w}_a$ is an eigenvector of $B_a$ with eigenvalue $H(f)$. With $A=r_e^{-2}-1$, differentiation gives $\Lambda f-1=H(f)[A d_f\sin\thetae/\sqrt{1-f}-1]$. The bracket is positive at $f=0.90$ for both geometries and increases up to the endpoint. The matrix in square brackets in Eq.~(\ref{dual}) then has just one positive eigenvalue, and the invertible $L_a$ preserves this inertia. Thus $\Hopt(B_a)=H(f)$ and the construction reaches the bound for the full classical mixture. At $f=1$ one uses $\mathbf{w}_a=\zh$ directly.

\section{Packet normalization and the radial expansion}\label{app:packet}
Let $r_i=\lvert\mathbf{p}_{i\perp}\rvert$, $z_1=p_{1z}$, $z_2=-p_{2z}$, and $p_{z,0}=105.79049\,\mathrm{MeV}$. For each leg the scalar amplitude in Eq.~(\ref{convolution}) is
\begin{align}
 f_i&=\sqrt{\frac{2E_i(2\pi)^3}{2\pi r_i t_r t_z B_0^2}}\,
   g\!\left(\frac{r_i-\kappa}{t_r}\right)
   g\!\left(\frac{z_i-p_{z,0}}{t_z}\right),\label{profile}\\
 B_j&=\int \dd x\,x^j g^2(x),\qquad t_i=\sigma_i\sqrt{B_0/B_2}
 \quad (i=r,z).\nonumber
\end{align}
We use $g(x)=e^{-x^2/4}H_0(8-\lvert x\rvert)/[H_0(8-\lvert x\rvert)+H_0(\lvert x\rvert-7)]$, where $H_0(\zeta)=e^{-1/\zeta}$ for $\zeta>0$ and zero otherwise. The factor $2E_i/r_i$ in the squared amplitude removes the shell and polar-coordinate weights, giving $\int \dd\Pi_i\,\lvert f_i\rvert^2=1$ and the specified rms widths. In the radial representation only $\lvert r_1-r_2\rvert<K<r_1+r_2$ contributes. For the 5\% packet this restriction cuts the support. A Cartesian transverse integral with $\mathbf{p}_{2\perp}=\mathbf{K}-\mathbf{p}_{1\perp}$ implements it without an endpoint singularity.

For nonzero $Q_z$, first boost along $z$ to zero total longitudinal momentum, keeping both transverse vectors fixed. Put $W=\sqrt{(Q^0)^2-Q_z^2}$, $\mu_i^2=m_e^2+r_i^2$, $e'_1=(W^2+\mu_1^2-\mu_2^2)/(2W)$, and $z'=\sqrt{(e'_1)^2-\mu_1^2}$. Only the solution with electron longitudinal momentum $+z'$ in this frame intersects the packet support. Solving the energy and longitudinal constraints in Eq.~(\ref{convolution}) leaves
\begin{equation}
 \frac{\dd^2 p_{1\perp}}{(2\pi)^2\,4\lvert p_{1z}E_2-p_{2z}E_1\rvert}
 =\frac{\dd^2 p_{1\perp}}{(2\pi)^2\,4Wz'}.
\end{equation}
This longitudinal boost determines the integration nodes. To evaluate the spin amplitudes we use the rotation-free boost to the full $Q$ rest frame described in Sec.~\ref{s:spin}. Combining the squared packet amplitude with the two-body phase space $\beta_\mu\,\dd\Omega^*/(32\pi^2)$ gives Eq.~(\ref{rs}). At fixed spatial momentum $\dd s=2Q^0\,\dd Q^0$ then gives Eq.~(\ref{measure}).

For a narrow packet near $K_0$, the support is interior to the triangle domain. In the two radial deviations the smooth kernel $\mathcal{K}$ includes the two angular Jacobians, the longitudinal profiles, and the helicity spinors and angular phases. After factoring out the common radial integral, the coefficient in Eq.~(\ref{leak}) is
\begin{equation}
\begin{aligned}
 \mathbf{a}_r &= \frac{\kappa^2\mu_{2,g}B_0}{2B_2}
       \left.\Pi_\perp(\partial_{r_1}^2+\partial_{r_2}^2)\mathcal{K}\right|_0,\\
 \mu_{2,g} &= \frac{\displaystyle\int \dd x\,x^2 g(x)}{\displaystyle\int \dd x\,g(x)}.
\end{aligned}
\end{equation}
The subscript $0$ denotes evaluation at $r_1=r_2=\kappa$ and $K=K_0$ after taking the radial derivatives with $Q^0$ held fixed. The inner product in Eq.~(\ref{compensate}) sums over the final spin and incident helicity indices. We evaluate the infidelity from the squared norm of the orthogonal amplitudes, avoiding subtraction of nearly equal probabilities at the displaced peak.

\section{Finite-packet bounds and luminosity}\label{app:bounds}
For sector $a$ take $\hat{\mathbf{a}}_a$ along its equal-radius nominal electron momentum at the specified $Q$ in the pair rest frame. Include the amplitude normalization in the positive integration weight
\begin{equation}
 \dd\omega =
 \frac{\sqrt{2}\,e^2}{\sqrt{s}}
 \sqrt{\frac{\beta_\mu}{32\pi^2(2Q^0)(2\pi)^4}}\,
 \frac{\lvert f_1 f_2\rvert\,\dd^2 p_{1\perp}}{(2\pi)^2\,4Wz'}.
\end{equation}
Equation~(\ref{nodebound}) bounds the sector-integrated current along its nominal direction by $L_a=2\int_a \dd\omega\sqrt{m_e^2+\lvert\hat{\mathbf{a}}_a\times\mathbf{p}_1^*\rvert^2}$. Let $a_{\mathrm{min}}$ bound the magnitude of the $z$ component of $D^{-1}\hat{\mathbf{a}}_a$ from below over the entire bin, and $b_{\mathrm{max}}$ bound the transverse component from above. Since $D$ is real symmetric, projecting $D\mathbf{j}$ onto $D^{-1}\hat{\mathbf{a}}_a$ recovers the bounded current component. Applying the triangle inequality to the target and orthogonal components, then taking the $L^2$ norm over kinematics, sectors, displacements, and all classical labels, gives
\begin{align}
 a_{\mathrm{min}}\sqrt{P_{\bin} F_z}&\le\sqrt{B_\parallel}+b_{\mathrm{max}}\sqrt{P_{\bin}(1-F_z)},\nonumber\\
 B_\parallel&=\sum_a\int_{\bin} \dd\mu\, L_a^2,\nonumber\\
 U_{\bin}(f)&=\frac{B_\parallel}{(a_{\mathrm{min}}\sqrt{f}-b_{\mathrm{max}}\sqrt{1-f})^2}. \label{packetbound}
\end{align}
The resulting $U_{\bin}(f)$ bounds $P_{\bin}$ when $F_z\ge f$ and the difference in parentheses is positive. Taking absolute values discards cancellations between nodes. Saturating the resulting envelope could require mutually incompatible spin and phase choices for a single beam. In the narrow and wide bins we use $(a_{\mathrm{min}},b_{\mathrm{max}})=(0.99268,0.07615)$ and $(0.99115,0.07841)$, respectively (rounded here). These bounds follow by enclosing the nominal transverse direction over the bin and using $\|D^{-1}-\mathbf{1}\|\le E_{*,\mathrm{max}}/m_\mu-1$. For the conservative bound, rectangles in the two local transverse components enclose the radial support. In each cell we bound the radial profiles and the departure from the nominal momentum before summing the positive amplitudes in each sector and squaring. We take $X$ along $\mathbf K$ relative to $K/2$ and $Y$ perpendicular to $\mathbf K$, so $r_{1,2}^2=(K/2\pm X)^2+Y^2$. The distance from $\kappa$ to each allowed radial interval sets an upper bound on its Gaussian factor. For a bin of azimuthal half-width $\Delta\phi_K$, the sign of $Y$ fixes the laboratory sector whenever $\lvert Y\rvert>(K/2+\lvert X\rvert)\tan\Delta\phi_K$. If this inequality cannot be guaranteed throughout a cell and the bin, we include both possible signs relative to the nominal root, with separate bounds on their departures. Enclosing the longitudinal profiles by their maxima and using the entire bin volume bounds $B_\parallel$ independently of the coherent quadrature.

To construct the polarized beams in Table~\ref{tab:bins}, we fix the pair-frame transformation at $Q_{\mathrm{ref}}=(2E_{\mathrm{lab}},K_{\mathrm{peak}},0,0)$ before preparing the beams. In this reference frame, $\nh_i$ is the direction of the electron or of the reversed positron momentum. For tilt $\tau$ set $\mathbf{w}_i=\zh\cos\tau-\nh_{i\perp}\sin\tau$, where $\nh_{i\perp}$ is the unit transverse direction. The electron and positron physical spin axes are respectively parallel and antiparallel to $T_{e,i}^{-1}\mathbf{w}_i$ with the local reference-frame energy. Each leg thus uses only its own momentum and the common classical setting. We return the spinors to the laboratory by rotation-free boosts. For the electron spinor $\chi$ and the auxiliary positron spinor $\eta$ we use the same north-chart convention. For each unit axis $\mathbf{a}$ the entries are $t=\sqrt{(1+a_z)/2}$ and $(a_x+ia_y)/(2t)$. The two-particle orbital factor is $e^{i\phi_1}$.

Write $(\tau_1,\tau_2;p)$ for a mixture with weights $1-p$ and $p$ for the first and second settings at incidence. Numerical settings denote $\tau$ in radians; $Z_{\mathrm{lab}}$ denotes electron $+z$ and positron $-z$ canonical spins fixed in the laboratory. For the narrow bin the threshold and matched preparations are $(0.098,0.275;0.007502478)$ and $(0.060,0.098;0.066240953)$, respectively. For the wide bin they are $(0.319,Z_{\mathrm{lab}};8.1306134\times 10^{-6})$ and $(0.275,0.319;0.096153375)$. We mix the unnormalized spin matrices and the luminosities with the same incident weights. For the wide matched mixture we set $f$ to the coherent fidelity at sixth order on a $144\times144$ transverse grid plus $10^{-8}$. With $P_i$ and $Z_i$ the total and target probabilities of setting $i$, the weight is $p=S_1/(S_1-S_2)$, where $S_i=Z_i-fP_i$. At outer quadrature orders five and six the polarized fidelity exceeds the coherent value by about $10^{-9}$ in the narrow bin and $10^{-8}$ in the wide bin. The sixth-order threshold fidelities are $0.990000001$ and $0.900000006$.

{\interlinepenalty=10000
For each normalized pair the axial crossing luminosity is
\nopagebreak
\begin{equation}
 \mathcal{L}_z=\int \dd t\,\dd^3 x\,(j_1^z n_2-n_1 j_2^z),
\end{equation}}
\noindent where $(n,\mathbf{j})=(\psi^\dagger\psi,\psi^\dagger\vct{\alpha}\psi)$ are the Dirac number density and current. The time integral gives the luminosity for one encounter at a specified displacement. For random relative displacements, the average integrated luminosity is $\overline{\mathcal{L}}_z=\langle\mathcal{L}_z\rangle_b$. For a classical incident mixture, $\overline{\mathcal{L}}_z$ is additionally averaged over the incident preparation probabilities. The effective cross section is then defined as $\sigma_{\bin}^{\mathrm{eff}}=P_{\bin}/\overline{\mathcal{L}}_z$, with numerator and denominator averaged separately under the same incident statistical weights before taking the ratio. 

Each transverse Dirac field is reconstructed from the occupied momenta, keeping the propagation phase at the central longitudinal momentum and the actual momentum-dependent spinor. The positron number current uses the charge-conjugate wave amplitude consistently. For the dephased leg we reconstruct and sum the two projected currents with their original norms. We approximate the longitudinal densities by a common unit-normalized profile $n_z$ drifting at velocities $\pm v$, $v=p_{z,0}/E_{\mathrm{lab}}$. The time weight $H(t)=2v\int \dd z\,n_z(z-vt)n_z(z+vt)$ integrates to unity and has Gaussian rms $1/(\sqrt{8}\,v\sigma_z)$ for the Gaussian core. The remaining transverse integral is that of $(j_1^z n_2-n_1 j_2^z)/(2v)$, averaged over $H(t)$ and the relative displacement. The typical neglected mixed radial--longitudinal dispersion phase is $1.8\times 10^{-4}$ for the quoted beam. Replacing the axial current overlap at the center of the encounter by the invariant flux built from the two local number currents changes it by less than $0.086\%$ for the tested preparations.

We independently evaluated the transverse overlap in momentum-transfer space using the autocorrelations of the spinor fields and Parseval's identity. For transverse momentum transfer $\mathbf{q}$, displacement averaging contributes $e^{-q_y^2\sigma_b^2/2}$. This gives $\overline{\mathcal{L}}_z=0.283147\,\mathrm{MeV}^2$ for the coherent beam and $0.309613\,\mathrm{MeV}^2$ for the narrow-bin threshold mixture, consistent with Table~\ref{tab:bins}. Conversion uses $1\,\mathrm{MeV}^{-2}=3.893793\times 10^5\,\mathrm{mb}$.

\onecolumngrid\clearpage\twocolumngrid
\bibliography{references}

\begin{thebibliography}{50}%
\makeatletter
\providecommand \@ifxundefined [1]{%
 \@ifx{#1\undefined}
}%
\providecommand \@ifnum [1]{%
 \ifnum #1\expandafter \@firstoftwo
 \else \expandafter \@secondoftwo
 \fi
}%
\providecommand \@ifx [1]{%
 \ifx #1\expandafter \@firstoftwo
 \else \expandafter \@secondoftwo
 \fi
}%
\providecommand \natexlab [1]{#1}%
\providecommand \enquote  [1]{``#1''}%
\providecommand \bibnamefont  [1]{#1}%
\providecommand \bibfnamefont [1]{#1}%
\providecommand \citenamefont [1]{#1}%
\providecommand \href@noop [0]{\@secondoftwo}%
\providecommand \href [0]{\begingroup \@sanitize@url \@href}%
\providecommand \@href[1]{\@@startlink{#1}\@@href}%
\providecommand \@@href[1]{\endgroup#1\@@endlink}%
\providecommand \@sanitize@url [0]{\catcode `\\12\catcode `\$12\catcode `\&12\catcode `\#12\catcode `\^12\catcode `\_12\catcode `\%12\relax}%
\providecommand \@@startlink[1]{}%
\providecommand \@@endlink[0]{}%
\providecommand \url  [0]{\begingroup\@sanitize@url \@url }%
\providecommand \@url [1]{\endgroup\@href {#1}{\urlprefix }}%
\providecommand \urlprefix  [0]{URL }%
\providecommand \Eprint [0]{\href }%
\providecommand \doibase [0]{https://doi.org/}%
\providecommand \selectlanguage [0]{\@gobble}%
\providecommand \bibinfo  [0]{\@secondoftwo}%
\providecommand \bibfield  [0]{\@secondoftwo}%
\providecommand \translation [1]{[#1]}%
\providecommand \BibitemOpen [0]{}%
\providecommand \bibitemStop [0]{}%
\providecommand \bibitemNoStop [0]{.\EOS\space}%
\providecommand \EOS [0]{\spacefactor3000\relax}%
\providecommand \BibitemShut  [1]{\csname bibitem#1\endcsname}%
\let\auto@bib@innerbib\@empty
\bibitem [{\citenamefont {Barr}\ \emph {et~al.}(2024)\citenamefont {Barr}, \citenamefont {Fabbrichesi}, \citenamefont {Floreanini}, \citenamefont {Gabrielli},\ and\ \citenamefont {Marzola}}]{Vortex23}%
  \BibitemOpen
  \bibfield  {author} {\bibinfo {author} {\bibfnamefont {A.~J.}\ \bibnamefont {Barr}}, \bibinfo {author} {\bibfnamefont {M.}~\bibnamefont {Fabbrichesi}}, \bibinfo {author} {\bibfnamefont {R.}~\bibnamefont {Floreanini}}, \bibinfo {author} {\bibfnamefont {E.}~\bibnamefont {Gabrielli}},\ and\ \bibinfo {author} {\bibfnamefont {L.}~\bibnamefont {Marzola}},\ }\bibfield  {title} {\bibinfo {title} {{Quantum entanglement and Bell inequality violation at colliders}},\ }\href {https://doi.org/10.1016/j.ppnp.2024.104134} {\bibfield  {journal} {\bibinfo  {journal} {Prog. Part. Nucl. Phys.}\ }\textbf {\bibinfo {volume} {139}},\ \bibinfo {pages} {104134} (\bibinfo {year} {2024})},\ \Eprint {https://arxiv.org/abs/2402.07972} {arXiv:2402.07972} \BibitemShut {NoStop}%
\bibitem [{\citenamefont {Fabbrichesi}\ and\ \citenamefont {Marzola}(2024)}]{Vortex22}%
  \BibitemOpen
  \bibfield  {author} {\bibinfo {author} {\bibfnamefont {M.}~\bibnamefont {Fabbrichesi}}\ and\ \bibinfo {author} {\bibfnamefont {L.}~\bibnamefont {Marzola}},\ }\bibfield  {title} {\bibinfo {title} {{Quantum tomography with $\tau$ leptons at the FCC-ee: Entanglement, Bell inequality violation, $\sin^2\theta_W$, and anomalous couplings}},\ }\href {https://doi.org/10.1103/PhysRevD.110.076004} {\bibfield  {journal} {\bibinfo  {journal} {Phys. Rev. D}\ }\textbf {\bibinfo {volume} {110}},\ \bibinfo {pages} {076004} (\bibinfo {year} {2024})},\ \Eprint {https://arxiv.org/abs/2405.09201} {arXiv:2405.09201} \BibitemShut {NoStop}%
\bibitem [{\citenamefont {Cervera-Lierta}\ \emph {et~al.}(2017)\citenamefont {Cervera-Lierta}, \citenamefont {Latorre}, \citenamefont {Rojo},\ and\ \citenamefont {Rottoli}}]{Vortex43}%
  \BibitemOpen
  \bibfield  {author} {\bibinfo {author} {\bibfnamefont {A.}~\bibnamefont {Cervera-Lierta}}, \bibinfo {author} {\bibfnamefont {J.~I.}\ \bibnamefont {Latorre}}, \bibinfo {author} {\bibfnamefont {J.}~\bibnamefont {Rojo}},\ and\ \bibinfo {author} {\bibfnamefont {L.}~\bibnamefont {Rottoli}},\ }\bibfield  {title} {\bibinfo {title} {{Maximal Entanglement in High Energy Physics}},\ }\href {https://doi.org/10.21468/SciPostPhys.3.5.036} {\bibfield  {journal} {\bibinfo  {journal} {SciPost Phys.}\ }\textbf {\bibinfo {volume} {3}},\ \bibinfo {pages} {036} (\bibinfo {year} {2017})},\ \Eprint {https://arxiv.org/abs/1703.02989} {arXiv:1703.02989} \BibitemShut {NoStop}%
\bibitem [{\citenamefont {Fedida}\ and\ \citenamefont {Serafini}(2023)}]{Vortex21}%
  \BibitemOpen
  \bibfield  {author} {\bibinfo {author} {\bibfnamefont {S.}~\bibnamefont {Fedida}}\ and\ \bibinfo {author} {\bibfnamefont {A.}~\bibnamefont {Serafini}},\ }\bibfield  {title} {\bibinfo {title} {{Tree-level entanglement in quantum electrodynamics}},\ }\href {https://doi.org/10.1103/PhysRevD.107.116007} {\bibfield  {journal} {\bibinfo  {journal} {Phys. Rev. D}\ }\textbf {\bibinfo {volume} {107}},\ \bibinfo {pages} {116007} (\bibinfo {year} {2023})},\ \Eprint {https://arxiv.org/abs/2209.01405} {arXiv:2209.01405} \BibitemShut {NoStop}%
\bibitem [{\citenamefont {Blasone}\ \emph {et~al.}(2025{\natexlab{a}})\citenamefont {Blasone}, \citenamefont {{De Siena}}, \citenamefont {Lambiase}, \citenamefont {Matrella},\ and\ \citenamefont {Micciola}}]{Vortex45}%
  \BibitemOpen
  \bibfield  {author} {\bibinfo {author} {\bibfnamefont {M.}~\bibnamefont {Blasone}}, \bibinfo {author} {\bibfnamefont {S.}~\bibnamefont {{De Siena}}}, \bibinfo {author} {\bibfnamefont {G.}~\bibnamefont {Lambiase}}, \bibinfo {author} {\bibfnamefont {C.}~\bibnamefont {Matrella}},\ and\ \bibinfo {author} {\bibfnamefont {B.}~\bibnamefont {Micciola}},\ }\bibfield  {title} {\bibinfo {title} {{Complete complementarity relations in tree level QED processes}},\ }\href {https://doi.org/10.1103/PhysRevD.111.016007} {\bibfield  {journal} {\bibinfo  {journal} {Phys. Rev. D}\ }\textbf {\bibinfo {volume} {111}},\ \bibinfo {pages} {016007} (\bibinfo {year} {2025}{\natexlab{a}})},\ \Eprint {https://arxiv.org/abs/2402.09195} {arXiv:2402.09195} \BibitemShut {NoStop}%
\bibitem [{\citenamefont {Blasone}\ \emph {et~al.}(2025{\natexlab{b}})\citenamefont {Blasone}, \citenamefont {{De Siena}}, \citenamefont {Lambiase}, \citenamefont {Matrella},\ and\ \citenamefont {Micciola}}]{Vortex46}%
  \BibitemOpen
  \bibfield  {author} {\bibinfo {author} {\bibfnamefont {M.}~\bibnamefont {Blasone}}, \bibinfo {author} {\bibfnamefont {S.}~\bibnamefont {{De Siena}}}, \bibinfo {author} {\bibfnamefont {G.}~\bibnamefont {Lambiase}}, \bibinfo {author} {\bibfnamefont {C.}~\bibnamefont {Matrella}},\ and\ \bibinfo {author} {\bibfnamefont {B.}~\bibnamefont {Micciola}},\ }\bibfield  {title} {\bibinfo {title} {{Entanglement dynamics in QED processes}},\ }\href {https://doi.org/10.1016/j.chaos.2025.116305} {\bibfield  {journal} {\bibinfo  {journal} {Chaos, Solitons \& Fractals}\ }\textbf {\bibinfo {volume} {195}},\ \bibinfo {pages} {116305} (\bibinfo {year} {2025}{\natexlab{b}})}\BibitemShut {NoStop}%
\bibitem [{\citenamefont {Blasone}\ \emph {et~al.}(2026)\citenamefont {Blasone}, \citenamefont {{De Siena}}, \citenamefont {Lambiase}, \citenamefont {Micciola},\ and\ \citenamefont {Simonov}}]{Vortex42}%
  \BibitemOpen
  \bibfield  {author} {\bibinfo {author} {\bibfnamefont {M.}~\bibnamefont {Blasone}}, \bibinfo {author} {\bibfnamefont {S.}~\bibnamefont {{De Siena}}}, \bibinfo {author} {\bibfnamefont {G.}~\bibnamefont {Lambiase}}, \bibinfo {author} {\bibfnamefont {B.}~\bibnamefont {Micciola}},\ and\ \bibinfo {author} {\bibfnamefont {K.}~\bibnamefont {Simonov}},\ }\bibfield  {title} {\bibinfo {title} {{Characterizing entanglement dynamics in QED scattering processes}},\ }\href {https://doi.org/10.1103/z2vg-n2ht} {\bibfield  {journal} {\bibinfo  {journal} {Phys. Rev. D}\ }\textbf {\bibinfo {volume} {114}},\ \bibinfo {pages} {L091301} (\bibinfo {year} {2026})},\ \Eprint {https://arxiv.org/abs/2604.10136} {arXiv:2604.10136} \BibitemShut {NoStop}%
\bibitem [{\citenamefont {Xie}\ and\ \citenamefont {Yang}(2026)}]{Vortex47}%
  \BibitemOpen
  \bibfield  {author} {\bibinfo {author} {\bibfnamefont {W.}~\bibnamefont {Xie}}\ and\ \bibinfo {author} {\bibfnamefont {J.-C.}\ \bibnamefont {Yang}},\ }\bibfield  {title} {\bibinfo {title} {{A collider as a quantum computer}},\ }\href {https://doi.org/10.1016/j.physletb.2026.141042} {\bibfield  {journal} {\bibinfo  {journal} {Phys. Lett. B}\ }\textbf {\bibinfo {volume} {882}},\ \bibinfo {pages} {141042} (\bibinfo {year} {2026})},\ \Eprint {https://arxiv.org/abs/2605.06907} {arXiv:2605.06907} \BibitemShut {NoStop}%
\bibitem [{\citenamefont {Guo}\ \emph {et~al.}(2026)\citenamefont {Guo}, \citenamefont {Han}, \citenamefont {Low},\ and\ \citenamefont {Su}}]{Vortex33}%
  \BibitemOpen
  \bibfield  {author} {\bibinfo {author} {\bibfnamefont {Y.-C.}\ \bibnamefont {Guo}}, \bibinfo {author} {\bibfnamefont {T.}~\bibnamefont {Han}}, \bibinfo {author} {\bibfnamefont {M.}~\bibnamefont {Low}},\ and\ \bibinfo {author} {\bibfnamefont {Y.}~\bibnamefont {Su}},\ }\bibfield  {title} {\bibinfo {title} {{Quantum tomography of fermion pairs in $e^+e^-$ collisions: Longitudinal beam polarization effects}},\ }\href {https://doi.org/10.1103/l5x9-z6zh} {\bibfield  {journal} {\bibinfo  {journal} {Phys. Rev. D}\ }\textbf {\bibinfo {volume} {114}},\ \bibinfo {pages} {113001} (\bibinfo {year} {2026})},\ \Eprint {https://arxiv.org/abs/2602.02719} {arXiv:2602.02719} \BibitemShut {NoStop}%
\bibitem [{\citenamefont {Altakach}\ \emph {et~al.}(2026)\citenamefont {Altakach}, \citenamefont {Lamba}, \citenamefont {Maltoni},\ and\ \citenamefont {Sakurai}}]{Vortex39}%
  \BibitemOpen
  \bibfield  {author} {\bibinfo {author} {\bibfnamefont {M.~M.}\ \bibnamefont {Altakach}}, \bibinfo {author} {\bibfnamefont {P.}~\bibnamefont {Lamba}}, \bibinfo {author} {\bibfnamefont {F.}~\bibnamefont {Maltoni}},\ and\ \bibinfo {author} {\bibfnamefont {K.}~\bibnamefont {Sakurai}},\ }\bibfield  {title} {\bibinfo {title} {{Quantum properties of heavy-fermion pairs at a lepton collider with polarised beams}},\ }\href {https://doi.org/10.1007/JHEP07(2026)091} {\bibfield  {journal} {\bibinfo  {journal} {J. High Energy Phys.}\ }\textbf {\bibinfo {volume} {2026}}\bibfield  {number} {\bibinfo  {number} { (07)},\ \bibinfo {pages} {091}},\ }\Eprint {https://arxiv.org/abs/2601.09558} {arXiv:2601.09558} \BibitemShut {NoStop}%
\bibitem [{\citenamefont {Fang}\ \emph {et~al.}(2026)\citenamefont {Fang}, \citenamefont {Bhoonah}, \citenamefont {Cheng}, \citenamefont {Han}, \citenamefont {Liu},\ and\ \citenamefont {Zhang}}]{Vortex32}%
  \BibitemOpen
  \bibfield  {author} {\bibinfo {author} {\bibfnamefont {Y.-J.}\ \bibnamefont {Fang}}, \bibinfo {author} {\bibfnamefont {A.}~\bibnamefont {Bhoonah}}, \bibinfo {author} {\bibfnamefont {K.}~\bibnamefont {Cheng}}, \bibinfo {author} {\bibfnamefont {T.}~\bibnamefont {Han}}, \bibinfo {author} {\bibfnamefont {Y.}~\bibnamefont {Liu}},\ and\ \bibinfo {author} {\bibfnamefont {H.}~\bibnamefont {Zhang}},\ }\href@noop {} {\bibinfo {title} {{Spin Correlation and Quantum Entanglement of Fermion Pairs in Transversely Polarized $e^-e^+$ Collisions}}} (\bibinfo {year} {2026}),\ \Eprint {https://arxiv.org/abs/2604.11887} {arXiv:2604.11887} \BibitemShut {NoStop}%
\bibitem [{\citenamefont {Zhang}\ \emph {et~al.}(2026)\citenamefont {Zhang}, \citenamefont {Cao},\ and\ \citenamefont {Feng}}]{Vortex133}%
  \BibitemOpen
  \bibfield  {author} {\bibinfo {author} {\bibfnamefont {H.-W.}\ \bibnamefont {Zhang}}, \bibinfo {author} {\bibfnamefont {X.}~\bibnamefont {Cao}},\ and\ \bibinfo {author} {\bibfnamefont {T.-F.}\ \bibnamefont {Feng}},\ }\bibfield  {title} {\bibinfo {title} {{Manipulating Bell nonlocality and entanglement in polarized electron-positron annihilation}},\ }\href {https://doi.org/10.1103/5br1-z3g9} {\bibfield  {journal} {\bibinfo  {journal} {Phys. Rev. D}\ }\textbf {\bibinfo {volume} {113}},\ \bibinfo {pages} {114022} (\bibinfo {year} {2026})},\ \Eprint {https://arxiv.org/abs/2602.10389} {arXiv:2602.10389} \BibitemShut {NoStop}%
\bibitem [{\citenamefont {Kouzakov}\ \emph {et~al.}(2019)\citenamefont {Kouzakov}, \citenamefont {Chotorlishvili}, \citenamefont {W{\"a}tzel}, \citenamefont {Berakdar},\ and\ \citenamefont {Ernst}}]{Vortex134}%
  \BibitemOpen
  \bibfield  {author} {\bibinfo {author} {\bibfnamefont {K.~A.}\ \bibnamefont {Kouzakov}}, \bibinfo {author} {\bibfnamefont {L.}~\bibnamefont {Chotorlishvili}}, \bibinfo {author} {\bibfnamefont {J.}~\bibnamefont {W{\"a}tzel}}, \bibinfo {author} {\bibfnamefont {J.}~\bibnamefont {Berakdar}},\ and\ \bibinfo {author} {\bibfnamefont {A.}~\bibnamefont {Ernst}},\ }\bibfield  {title} {\bibinfo {title} {{Entanglement balance of quantum $(e,2e)$ scattering processes}},\ }\href {https://doi.org/10.1103/PhysRevA.100.022311} {\bibfield  {journal} {\bibinfo  {journal} {Phys. Rev. A}\ }\textbf {\bibinfo {volume} {100}},\ \bibinfo {pages} {022311} (\bibinfo {year} {2019})},\ \Eprint {https://arxiv.org/abs/1908.04508} {arXiv:1908.04508} \BibitemShut {NoStop}%
\bibitem [{\citenamefont {Spanner}\ and\ \citenamefont {Brumer}(2007)}]{Vortex136}%
  \BibitemOpen
  \bibfield  {author} {\bibinfo {author} {\bibfnamefont {M.}~\bibnamefont {Spanner}}\ and\ \bibinfo {author} {\bibfnamefont {P.}~\bibnamefont {Brumer}},\ }\bibfield  {title} {\bibinfo {title} {{Entanglement and timing-based mechanisms in the coherent control of scattering processes}},\ }\href {https://doi.org/10.1103/PhysRevA.76.013408} {\bibfield  {journal} {\bibinfo  {journal} {Phys. Rev. A}\ }\textbf {\bibinfo {volume} {76}},\ \bibinfo {pages} {013408} (\bibinfo {year} {2007})},\ \Eprint {https://arxiv.org/abs/0706.3469} {arXiv:0706.3469} \BibitemShut {NoStop}%
\bibitem [{\citenamefont {Lloyd}\ \emph {et~al.}(2017)\citenamefont {Lloyd}, \citenamefont {Babiker}, \citenamefont {Thirunavukkarasu},\ and\ \citenamefont {Yuan}}]{Vortex01}%
  \BibitemOpen
  \bibfield  {author} {\bibinfo {author} {\bibfnamefont {S.~M.}\ \bibnamefont {Lloyd}}, \bibinfo {author} {\bibfnamefont {M.}~\bibnamefont {Babiker}}, \bibinfo {author} {\bibfnamefont {G.}~\bibnamefont {Thirunavukkarasu}},\ and\ \bibinfo {author} {\bibfnamefont {J.}~\bibnamefont {Yuan}},\ }\bibfield  {title} {\bibinfo {title} {{Electron vortices: Beams with orbital angular momentum}},\ }\href {https://doi.org/10.1103/RevModPhys.89.035004} {\bibfield  {journal} {\bibinfo  {journal} {Rev. Mod. Phys.}\ }\textbf {\bibinfo {volume} {89}},\ \bibinfo {pages} {035004} (\bibinfo {year} {2017})}\BibitemShut {NoStop}%
\bibitem [{\citenamefont {Bliokh}\ \emph {et~al.}(2017)\citenamefont {Bliokh}, \citenamefont {Ivanov}, \citenamefont {Guzzinati}, \citenamefont {Clark}, \citenamefont {{Van Boxem}}, \citenamefont {B{\'e}ch{\'e}}, \citenamefont {Juchtmans}, \citenamefont {Alonso}, \citenamefont {Schattschneider}, \citenamefont {Nori},\ and\ \citenamefont {Verbeeck}}]{Vortex02}%
  \BibitemOpen
  \bibfield  {author} {\bibinfo {author} {\bibfnamefont {K.~Y.}\ \bibnamefont {Bliokh}}, \bibinfo {author} {\bibfnamefont {I.~P.}\ \bibnamefont {Ivanov}}, \bibinfo {author} {\bibfnamefont {G.}~\bibnamefont {Guzzinati}}, \bibinfo {author} {\bibfnamefont {L.}~\bibnamefont {Clark}}, \bibinfo {author} {\bibfnamefont {R.}~\bibnamefont {{Van Boxem}}}, \bibinfo {author} {\bibfnamefont {A.}~\bibnamefont {B{\'e}ch{\'e}}}, \bibinfo {author} {\bibfnamefont {R.}~\bibnamefont {Juchtmans}}, \bibinfo {author} {\bibfnamefont {M.~A.}\ \bibnamefont {Alonso}}, \bibinfo {author} {\bibfnamefont {P.}~\bibnamefont {Schattschneider}}, \bibinfo {author} {\bibfnamefont {F.}~\bibnamefont {Nori}},\ and\ \bibinfo {author} {\bibfnamefont {J.}~\bibnamefont {Verbeeck}},\ }\bibfield  {title} {\bibinfo {title} {Theory and applications of free-electron vortex states},\ }\href {https://doi.org/10.1016/j.physrep.2017.05.006} {\bibfield  {journal} {\bibinfo  {journal} {Phys. Rep.}\ }\textbf {\bibinfo {volume} {690}},\ \bibinfo {pages} {1} (\bibinfo {year} {2017})}\BibitemShut {NoStop}%
\bibitem [{\citenamefont {Karlovets}\ \emph {et~al.}(2022)\citenamefont {Karlovets}, \citenamefont {Baturin}, \citenamefont {Geloni}, \citenamefont {Sizykh},\ and\ \citenamefont {Serbo}}]{Vortex13}%
  \BibitemOpen
  \bibfield  {author} {\bibinfo {author} {\bibfnamefont {D.~V.}\ \bibnamefont {Karlovets}}, \bibinfo {author} {\bibfnamefont {S.~S.}\ \bibnamefont {Baturin}}, \bibinfo {author} {\bibfnamefont {G.}~\bibnamefont {Geloni}}, \bibinfo {author} {\bibfnamefont {G.~K.}\ \bibnamefont {Sizykh}},\ and\ \bibinfo {author} {\bibfnamefont {V.~G.}\ \bibnamefont {Serbo}},\ }\bibfield  {title} {\bibinfo {title} {{Generation of vortex particles via generalized measurements}},\ }\href {https://doi.org/10.1140/epjc/s10052-022-10991-w} {\bibfield  {journal} {\bibinfo  {journal} {Eur. Phys. J. C}\ }\textbf {\bibinfo {volume} {82}},\ \bibinfo {pages} {1008} (\bibinfo {year} {2022})},\ \Eprint {https://arxiv.org/abs/2201.07997} {arXiv:2201.07997} \BibitemShut {NoStop}%
\bibitem [{\citenamefont {Bu}\ \emph {et~al.}(2021)\citenamefont {Bu}, \citenamefont {Ji}, \citenamefont {Lei}, \citenamefont {Hu}, \citenamefont {Zhang},\ and\ \citenamefont {Shen}}]{Vortex26}%
  \BibitemOpen
  \bibfield  {author} {\bibinfo {author} {\bibfnamefont {Z.}~\bibnamefont {Bu}}, \bibinfo {author} {\bibfnamefont {L.}~\bibnamefont {Ji}}, \bibinfo {author} {\bibfnamefont {S.}~\bibnamefont {Lei}}, \bibinfo {author} {\bibfnamefont {H.}~\bibnamefont {Hu}}, \bibinfo {author} {\bibfnamefont {X.}~\bibnamefont {Zhang}},\ and\ \bibinfo {author} {\bibfnamefont {B.}~\bibnamefont {Shen}},\ }\bibfield  {title} {\bibinfo {title} {{Twisted Breit-Wheeler electron-positron pair creation via vortex gamma photons}},\ }\href {https://doi.org/10.1103/PhysRevResearch.3.043159} {\bibfield  {journal} {\bibinfo  {journal} {Phys. Rev. Research}\ }\textbf {\bibinfo {volume} {3}},\ \bibinfo {pages} {043159} (\bibinfo {year} {2021})},\ \Eprint {https://arxiv.org/abs/2107.06502} {arXiv:2107.06502} \BibitemShut {NoStop}%
\bibitem [{\citenamefont {Ababekri}\ \emph {et~al.}(2024)\citenamefont {Ababekri}, \citenamefont {Zhou}, \citenamefont {Guo}, \citenamefont {Ren}, \citenamefont {Kou}, \citenamefont {Zhao}, \citenamefont {Li},\ and\ \citenamefont {Li}}]{Vortex28}%
  \BibitemOpen
  \bibfield  {author} {\bibinfo {author} {\bibfnamefont {M.}~\bibnamefont {Ababekri}}, \bibinfo {author} {\bibfnamefont {J.-L.}\ \bibnamefont {Zhou}}, \bibinfo {author} {\bibfnamefont {R.-T.}\ \bibnamefont {Guo}}, \bibinfo {author} {\bibfnamefont {Y.-Z.}\ \bibnamefont {Ren}}, \bibinfo {author} {\bibfnamefont {Y.-H.}\ \bibnamefont {Kou}}, \bibinfo {author} {\bibfnamefont {Q.}~\bibnamefont {Zhao}}, \bibinfo {author} {\bibfnamefont {Z.-P.}\ \bibnamefont {Li}},\ and\ \bibinfo {author} {\bibfnamefont {J.-X.}\ \bibnamefont {Li}},\ }\bibfield  {title} {\bibinfo {title} {{Generation of ultrarelativistic vortex leptons with large orbital angular momenta}},\ }\href {https://doi.org/10.1103/PhysRevD.110.076024} {\bibfield  {journal} {\bibinfo  {journal} {Phys. Rev. D}\ }\textbf {\bibinfo {volume} {110}},\ \bibinfo {pages} {076024} (\bibinfo {year} {2024})},\ \Eprint {https://arxiv.org/abs/2404.11952} {arXiv:2404.11952} \BibitemShut {NoStop}%
\bibitem [{\citenamefont {Liao}\ \emph {et~al.}(2025)\citenamefont {Liao}, \citenamefont {Wang},\ and\ \citenamefont {Wu}}]{Vortex29}%
  \BibitemOpen
  \bibfield  {author} {\bibinfo {author} {\bibfnamefont {Y.}~\bibnamefont {Liao}}, \bibinfo {author} {\bibfnamefont {Q.-Y.}\ \bibnamefont {Wang}},\ and\ \bibinfo {author} {\bibfnamefont {Y.}~\bibnamefont {Wu}},\ }\bibfield  {title} {\bibinfo {title} {{All-vortex nonlinear Compton scattering in a polarized laser field}},\ }\href {https://doi.org/10.1103/gxs8-vgbj} {\bibfield  {journal} {\bibinfo  {journal} {Phys. Rev. D}\ }\textbf {\bibinfo {volume} {112}},\ \bibinfo {pages} {033004} (\bibinfo {year} {2025})},\ \Eprint {https://arxiv.org/abs/2504.04425} {arXiv:2504.04425} \BibitemShut {NoStop}%
\bibitem [{\citenamefont {Hu}\ \emph {et~al.}(2026)\citenamefont {Hu}, \citenamefont {Zhang},\ and\ \citenamefont {Shen}}]{Vortex00}%
  \BibitemOpen
  \bibfield  {author} {\bibinfo {author} {\bibfnamefont {J.}~\bibnamefont {Hu}}, \bibinfo {author} {\bibfnamefont {Y.}~\bibnamefont {Zhang}},\ and\ \bibinfo {author} {\bibfnamefont {H.}~\bibnamefont {Shen}},\ }\bibfield  {title} {\bibinfo {title} {{Vortex nucleons as partial-wave filters in nucleon-nucleon scattering}},\ }\href {https://doi.org/10.1103/4zhq-85qz} {\bibfield  {journal} {\bibinfo  {journal} {Phys. Rev. C}\ }\textbf {\bibinfo {volume} {114}},\ \bibinfo {pages} {034012} (\bibinfo {year} {2026})},\ \Eprint {https://arxiv.org/abs/2606.18735} {arXiv:2606.18735 [nucl-th]} \BibitemShut {NoStop}%
\bibitem [{\citenamefont {Ivanov}(2011)}]{Vortex05}%
  \BibitemOpen
  \bibfield  {author} {\bibinfo {author} {\bibfnamefont {I.~P.}\ \bibnamefont {Ivanov}},\ }\bibfield  {title} {\bibinfo {title} {{Colliding particles carrying nonzero orbital angular momentum}},\ }\href {https://doi.org/10.1103/PhysRevD.83.093001} {\bibfield  {journal} {\bibinfo  {journal} {Phys. Rev. D}\ }\textbf {\bibinfo {volume} {83}},\ \bibinfo {pages} {093001} (\bibinfo {year} {2011})},\ \Eprint {https://arxiv.org/abs/1101.5575} {arXiv:1101.5575} \BibitemShut {NoStop}%
\bibitem [{\citenamefont {Ivanov}\ \emph {et~al.}(2016{\natexlab{a}})\citenamefont {Ivanov}, \citenamefont {Seipt}, \citenamefont {Surzhykov},\ and\ \citenamefont {Fritzsche}}]{Vortex34}%
  \BibitemOpen
  \bibfield  {author} {\bibinfo {author} {\bibfnamefont {I.~P.}\ \bibnamefont {Ivanov}}, \bibinfo {author} {\bibfnamefont {D.}~\bibnamefont {Seipt}}, \bibinfo {author} {\bibfnamefont {A.}~\bibnamefont {Surzhykov}},\ and\ \bibinfo {author} {\bibfnamefont {S.}~\bibnamefont {Fritzsche}},\ }\bibfield  {title} {\bibinfo {title} {{Double-slit experiment in momentum space}},\ }\href {https://doi.org/10.1209/0295-5075/115/41001} {\bibfield  {journal} {\bibinfo  {journal} {EPL}\ }\textbf {\bibinfo {volume} {115}},\ \bibinfo {pages} {41001} (\bibinfo {year} {2016}{\natexlab{a}})},\ \Eprint {https://arxiv.org/abs/1606.04732} {arXiv:1606.04732} \BibitemShut {NoStop}%
\bibitem [{\citenamefont {Ivanov}(2022)}]{Vortex08}%
  \BibitemOpen
  \bibfield  {author} {\bibinfo {author} {\bibfnamefont {I.~P.}\ \bibnamefont {Ivanov}},\ }\bibfield  {title} {\bibinfo {title} {{Promises and challenges of high-energy vortex states collisions}},\ }\href {https://doi.org/10.1016/j.ppnp.2022.103987} {\bibfield  {journal} {\bibinfo  {journal} {Prog. Part. Nucl. Phys.}\ }\textbf {\bibinfo {volume} {127}},\ \bibinfo {pages} {103987} (\bibinfo {year} {2022})},\ \Eprint {https://arxiv.org/abs/2205.00412} {arXiv:2205.00412} \BibitemShut {NoStop}%
\bibitem [{\citenamefont {Ivanov}(2012{\natexlab{a}})}]{Vortex60}%
  \BibitemOpen
  \bibfield  {author} {\bibinfo {author} {\bibfnamefont {I.~P.}\ \bibnamefont {Ivanov}},\ }\bibfield  {title} {\bibinfo {title} {{Measuring the phase of the scattering amplitude with vortex beams}},\ }\href {https://doi.org/10.1103/PhysRevD.85.076001} {\bibfield  {journal} {\bibinfo  {journal} {Phys. Rev. D}\ }\textbf {\bibinfo {volume} {85}},\ \bibinfo {pages} {076001} (\bibinfo {year} {2012}{\natexlab{a}})},\ \Eprint {https://arxiv.org/abs/1201.5040} {arXiv:1201.5040} \BibitemShut {NoStop}%
\bibitem [{\citenamefont {Ivanov}\ \emph {et~al.}(2016{\natexlab{b}})\citenamefont {Ivanov}, \citenamefont {Seipt}, \citenamefont {Surzhykov},\ and\ \citenamefont {Fritzsche}}]{Vortex131}%
  \BibitemOpen
  \bibfield  {author} {\bibinfo {author} {\bibfnamefont {I.~P.}\ \bibnamefont {Ivanov}}, \bibinfo {author} {\bibfnamefont {D.}~\bibnamefont {Seipt}}, \bibinfo {author} {\bibfnamefont {A.}~\bibnamefont {Surzhykov}},\ and\ \bibinfo {author} {\bibfnamefont {S.}~\bibnamefont {Fritzsche}},\ }\bibfield  {title} {\bibinfo {title} {{Elastic scattering of vortex electrons provides direct access to the Coulomb phase}},\ }\href {https://doi.org/10.1103/PhysRevD.94.076001} {\bibfield  {journal} {\bibinfo  {journal} {Phys. Rev. D}\ }\textbf {\bibinfo {volume} {94}},\ \bibinfo {pages} {076001} (\bibinfo {year} {2016}{\natexlab{b}})},\ \Eprint {https://arxiv.org/abs/1608.06551} {arXiv:1608.06551} \BibitemShut {NoStop}%
\bibitem [{\citenamefont {Wong}\ \emph {et~al.}(2021)\citenamefont {Wong}, \citenamefont {Rivera}, \citenamefont {Murdia}, \citenamefont {Christensen}, \citenamefont {Joannopoulos}, \citenamefont {Soljačić},\ and\ \citenamefont {Kaminer}}]{Vortex36}%
  \BibitemOpen
  \bibfield  {author} {\bibinfo {author} {\bibfnamefont {L.~J.}\ \bibnamefont {Wong}}, \bibinfo {author} {\bibfnamefont {N.}~\bibnamefont {Rivera}}, \bibinfo {author} {\bibfnamefont {C.}~\bibnamefont {Murdia}}, \bibinfo {author} {\bibfnamefont {T.}~\bibnamefont {Christensen}}, \bibinfo {author} {\bibfnamefont {J.~D.}\ \bibnamefont {Joannopoulos}}, \bibinfo {author} {\bibfnamefont {M.}~\bibnamefont {Soljačić}},\ and\ \bibinfo {author} {\bibfnamefont {I.}~\bibnamefont {Kaminer}},\ }\bibfield  {title} {\bibinfo {title} {{Control of quantum electrodynamical processes by shaping electron wavepackets}},\ }\href {https://doi.org/10.1038/s41467-021-21367-1} {\bibfield  {journal} {\bibinfo  {journal} {Nat. Commun.}\ }\textbf {\bibinfo {volume} {12}},\ \bibinfo {pages} {1700} (\bibinfo {year} {2021})},\ \Eprint {https://arxiv.org/abs/2011.00714} {arXiv:2011.00714} \BibitemShut {NoStop}%
\bibitem [{\citenamefont {Ivanov}\ \emph {et~al.}(2020{\natexlab{a}})\citenamefont {Ivanov}, \citenamefont {Korchagin}, \citenamefont {Pimikov},\ and\ \citenamefont {Zhang}}]{Vortex130}%
  \BibitemOpen
  \bibfield  {author} {\bibinfo {author} {\bibfnamefont {I.~P.}\ \bibnamefont {Ivanov}}, \bibinfo {author} {\bibfnamefont {N.}~\bibnamefont {Korchagin}}, \bibinfo {author} {\bibfnamefont {A.}~\bibnamefont {Pimikov}},\ and\ \bibinfo {author} {\bibfnamefont {P.}~\bibnamefont {Zhang}},\ }\bibfield  {title} {\bibinfo {title} {{Kinematic surprises in twisted-particle collisions}},\ }\href {https://doi.org/10.1103/PhysRevD.101.016007} {\bibfield  {journal} {\bibinfo  {journal} {Phys. Rev. D}\ }\textbf {\bibinfo {volume} {101}},\ \bibinfo {pages} {016007} (\bibinfo {year} {2020}{\natexlab{a}})},\ \Eprint {https://arxiv.org/abs/1911.09528} {arXiv:1911.09528} \BibitemShut {NoStop}%
\bibitem [{\citenamefont {Ivanov}\ \emph {et~al.}(2020{\natexlab{b}})\citenamefont {Ivanov}, \citenamefont {Korchagin}, \citenamefont {Pimikov},\ and\ \citenamefont {Zhang}}]{Vortex31}%
  \BibitemOpen
  \bibfield  {author} {\bibinfo {author} {\bibfnamefont {I.~P.}\ \bibnamefont {Ivanov}}, \bibinfo {author} {\bibfnamefont {N.}~\bibnamefont {Korchagin}}, \bibinfo {author} {\bibfnamefont {A.}~\bibnamefont {Pimikov}},\ and\ \bibinfo {author} {\bibfnamefont {P.}~\bibnamefont {Zhang}},\ }\bibfield  {title} {\bibinfo {title} {{Doing spin physics with unpolarized particles}},\ }\href {https://doi.org/10.1103/PhysRevLett.124.192001} {\bibfield  {journal} {\bibinfo  {journal} {Phys. Rev. Lett.}\ }\textbf {\bibinfo {volume} {124}},\ \bibinfo {pages} {192001} (\bibinfo {year} {2020}{\natexlab{b}})},\ \Eprint {https://arxiv.org/abs/1911.08423} {arXiv:1911.08423} \BibitemShut {NoStop}%
\bibitem [{\citenamefont {Ivanov}\ \emph {et~al.}(2020{\natexlab{c}})\citenamefont {Ivanov}, \citenamefont {Korchagin}, \citenamefont {Pimikov},\ and\ \citenamefont {Zhang}}]{Vortex07}%
  \BibitemOpen
  \bibfield  {author} {\bibinfo {author} {\bibfnamefont {I.~P.}\ \bibnamefont {Ivanov}}, \bibinfo {author} {\bibfnamefont {N.}~\bibnamefont {Korchagin}}, \bibinfo {author} {\bibfnamefont {A.}~\bibnamefont {Pimikov}},\ and\ \bibinfo {author} {\bibfnamefont {P.}~\bibnamefont {Zhang}},\ }\bibfield  {title} {\bibinfo {title} {{Twisted particle collisions: A new tool for spin physics}},\ }\href {https://doi.org/10.1103/PhysRevD.101.096010} {\bibfield  {journal} {\bibinfo  {journal} {Phys. Rev. D}\ }\textbf {\bibinfo {volume} {101}},\ \bibinfo {pages} {096010} (\bibinfo {year} {2020}{\natexlab{c}})},\ \Eprint {https://arxiv.org/abs/2002.01703} {arXiv:2002.01703} \BibitemShut {NoStop}%
\bibitem [{\citenamefont {Korchagin}(2025)}]{Vortex15}%
  \BibitemOpen
  \bibfield  {author} {\bibinfo {author} {\bibfnamefont {N.}~\bibnamefont {Korchagin}},\ }\bibfield  {title} {\bibinfo {title} {{Studying timelike proton form factors using vortex state $p\bar p$ annihilation}},\ }\href {https://doi.org/10.1103/PhysRevD.111.076005} {\bibfield  {journal} {\bibinfo  {journal} {Phys. Rev. D}\ }\textbf {\bibinfo {volume} {111}},\ \bibinfo {pages} {076005} (\bibinfo {year} {2025})},\ \Eprint {https://arxiv.org/abs/2403.08949} {arXiv:2403.08949} \BibitemShut {NoStop}%
\bibitem [{\citenamefont {Ivanov}(2012{\natexlab{b}})}]{Vortex135}%
  \BibitemOpen
  \bibfield  {author} {\bibinfo {author} {\bibfnamefont {I.~P.}\ \bibnamefont {Ivanov}},\ }\bibfield  {title} {\bibinfo {title} {{Creation of two vortex-entangled beams in a vortex-beam collision with a plane wave}},\ }\href {https://doi.org/10.1103/PhysRevA.85.033813} {\bibfield  {journal} {\bibinfo  {journal} {Phys. Rev. A}\ }\textbf {\bibinfo {volume} {85}},\ \bibinfo {pages} {033813} (\bibinfo {year} {2012}{\natexlab{b}})},\ \Eprint {https://arxiv.org/abs/1110.5760} {arXiv:1110.5760} \BibitemShut {NoStop}%
\bibitem [{\citenamefont {Liao}\ \emph {et~al.}(2026{\natexlab{a}})\citenamefont {Liao}, \citenamefont {Wang},\ and\ \citenamefont {Wu}}]{Vortex41}%
  \BibitemOpen
  \bibfield  {author} {\bibinfo {author} {\bibfnamefont {Y.}~\bibnamefont {Liao}}, \bibinfo {author} {\bibfnamefont {Q.-Y.}\ \bibnamefont {Wang}},\ and\ \bibinfo {author} {\bibfnamefont {Y.}~\bibnamefont {Wu}},\ }\href@noop {} {\bibinfo {title} {{Off-axis vortex scattering of electron-positron annihilation into a photon pair}}} (\bibinfo {year} {2026}{\natexlab{a}}),\ \Eprint {https://arxiv.org/abs/2601.07530} {arXiv:2601.07530} \BibitemShut {NoStop}%
\bibitem [{\citenamefont {Liao}\ \emph {et~al.}(2026{\natexlab{b}})\citenamefont {Liao}, \citenamefont {Teng},\ and\ \citenamefont {Wang}}]{Vortex83}%
  \BibitemOpen
  \bibfield  {author} {\bibinfo {author} {\bibfnamefont {Y.}~\bibnamefont {Liao}}, \bibinfo {author} {\bibfnamefont {Z.}~\bibnamefont {Teng}},\ and\ \bibinfo {author} {\bibfnamefont {H.-L.}\ \bibnamefont {Wang}},\ }\href@noop {} {\bibinfo {title} {{Backward Compton scattering with three vortex particles}}} (\bibinfo {year} {2026}{\natexlab{b}}),\ \Eprint {https://arxiv.org/abs/2609.08758} {arXiv:2609.08758 [hep-ph]} \BibitemShut {NoStop}%
\bibitem [{\citenamefont {Zhao}(2024)}]{Vortex132}%
  \BibitemOpen
  \bibfield  {author} {\bibinfo {author} {\bibfnamefont {P.}~\bibnamefont {Zhao}},\ }\bibfield  {title} {\bibinfo {title} {{Momentum space oscillation properties of vortex states collision}},\ }\href {https://doi.org/10.1103/PhysRevD.109.096015} {\bibfield  {journal} {\bibinfo  {journal} {Phys. Rev. D}\ }\textbf {\bibinfo {volume} {109}},\ \bibinfo {pages} {096015} (\bibinfo {year} {2024})},\ \Eprint {https://arxiv.org/abs/2312.00424} {arXiv:2312.00424} \BibitemShut {NoStop}%
\bibitem [{\citenamefont {Yang}\ and\ \citenamefont {Ivanov}(2026)}]{Vortex17}%
  \BibitemOpen
  \bibfield  {author} {\bibinfo {author} {\bibfnamefont {Y.}~\bibnamefont {Yang}}\ and\ \bibinfo {author} {\bibfnamefont {I.~P.}\ \bibnamefont {Ivanov}},\ }\bibfield  {title} {\bibinfo {title} {{Universal features of high-energy scattering of Laguerre-Gaussian states}},\ }\href {https://doi.org/10.1103/h5bv-6sl5} {\bibfield  {journal} {\bibinfo  {journal} {Phys. Rev. D}\ }\textbf {\bibinfo {volume} {113}},\ \bibinfo {pages} {116020} (\bibinfo {year} {2026})},\ \Eprint {https://arxiv.org/abs/2604.00575} {arXiv:2604.00575} \BibitemShut {NoStop}%
\bibitem [{\citenamefont {Bystritskiy}\ \emph {et~al.}(2005)\citenamefont {Bystritskiy}, \citenamefont {Kuraev}, \citenamefont {Fedotovich},\ and\ \citenamefont {Ignatov}}]{Threshold}%
  \BibitemOpen
  \bibfield  {author} {\bibinfo {author} {\bibfnamefont {Y.~M.}\ \bibnamefont {Bystritskiy}}, \bibinfo {author} {\bibfnamefont {E.~A.}\ \bibnamefont {Kuraev}}, \bibinfo {author} {\bibfnamefont {G.~V.}\ \bibnamefont {Fedotovich}},\ and\ \bibinfo {author} {\bibfnamefont {F.~V.}\ \bibnamefont {Ignatov}},\ }\bibfield  {title} {\bibinfo {title} {{Cross sections of muon and charged pion pair production in electron-positron annihilation near the threshold}},\ }\href {https://doi.org/10.1103/PhysRevD.72.114019} {\bibfield  {journal} {\bibinfo  {journal} {Phys. Rev. D}\ }\textbf {\bibinfo {volume} {72}},\ \bibinfo {pages} {114019} (\bibinfo {year} {2005})},\ \Eprint {https://arxiv.org/abs/hep-ph/0505236} {arXiv:hep-ph/0505236} \BibitemShut {NoStop}%
\bibitem [{\citenamefont {Cheng}\ \emph {et~al.}(2025)\citenamefont {Cheng}, \citenamefont {Han},\ and\ \citenamefont {Low}}]{Vortex37}%
  \BibitemOpen
  \bibfield  {author} {\bibinfo {author} {\bibfnamefont {K.}~\bibnamefont {Cheng}}, \bibinfo {author} {\bibfnamefont {T.}~\bibnamefont {Han}},\ and\ \bibinfo {author} {\bibfnamefont {M.}~\bibnamefont {Low}},\ }\bibfield  {title} {\bibinfo {title} {{Optimizing entanglement and Bell inequality violation in top antitop events}},\ }\href {https://doi.org/10.1103/PhysRevD.111.033004} {\bibfield  {journal} {\bibinfo  {journal} {Phys. Rev. D}\ }\textbf {\bibinfo {volume} {111}},\ \bibinfo {pages} {033004} (\bibinfo {year} {2025})},\ \Eprint {https://arxiv.org/abs/2407.01672} {arXiv:2407.01672} \BibitemShut {NoStop}%
\bibitem [{\citenamefont {Gingrich}\ and\ \citenamefont {Adami}(2002)}]{Vortex38}%
  \BibitemOpen
  \bibfield  {author} {\bibinfo {author} {\bibfnamefont {R.~M.}\ \bibnamefont {Gingrich}}\ and\ \bibinfo {author} {\bibfnamefont {C.}~\bibnamefont {Adami}},\ }\bibfield  {title} {\bibinfo {title} {{Quantum Entanglement of Moving Bodies}},\ }\href {https://doi.org/10.1103/PhysRevLett.89.270402} {\bibfield  {journal} {\bibinfo  {journal} {Phys. Rev. Lett.}\ }\textbf {\bibinfo {volume} {89}},\ \bibinfo {pages} {270402} (\bibinfo {year} {2002})},\ \Eprint {https://arxiv.org/abs/quant-ph/0205179} {arXiv:quant-ph/0205179} \BibitemShut {NoStop}%
\bibitem [{\citenamefont {Fabbrichesi}\ \emph {et~al.}(2026)\citenamefont {Fabbrichesi}, \citenamefont {Floreanini},\ and\ \citenamefont {Marzola}}]{Vortex137}%
  \BibitemOpen
  \bibfield  {author} {\bibinfo {author} {\bibfnamefont {M.}~\bibnamefont {Fabbrichesi}}, \bibinfo {author} {\bibfnamefont {R.}~\bibnamefont {Floreanini}},\ and\ \bibinfo {author} {\bibfnamefont {L.}~\bibnamefont {Marzola}},\ }\href@noop {} {\bibinfo {title} {{A study of entanglement among particle momenta, I: $\tau$-lepton pairs at Belle II}}} (\bibinfo {year} {2026}),\ \Eprint {https://arxiv.org/abs/2606.24468} {arXiv:2606.24468 [hep-ph]} \BibitemShut {NoStop}%
\bibitem [{\citenamefont {Durupt}\ \emph {et~al.}(2026)\citenamefont {Durupt}, \citenamefont {Maltoni},\ and\ \citenamefont {Mattelaer}}]{Vortex25}%
  \BibitemOpen
  \bibfield  {author} {\bibinfo {author} {\bibfnamefont {V.}~\bibnamefont {Durupt}}, \bibinfo {author} {\bibfnamefont {F.}~\bibnamefont {Maltoni}},\ and\ \bibinfo {author} {\bibfnamefont {O.}~\bibnamefont {Mattelaer}},\ }\bibfield  {title} {\bibinfo {title} {{Automated computation of spin-density matrices and quantum observables for collider physics}},\ }\href {https://doi.org/10.1007/JHEP04(2026)103} {\bibfield  {journal} {\bibinfo  {journal} {J. High Energy Phys.}\ }\textbf {\bibinfo {volume} {2026}}\bibfield  {number} {\bibinfo  {number} { (04)},\ \bibinfo {pages} {103}},\ }\Eprint {https://arxiv.org/abs/2510.17730} {arXiv:2510.17730} \BibitemShut {NoStop}%
\bibitem [{\citenamefont {Wootters}(1998)}]{Wootters}%
  \BibitemOpen
  \bibfield  {author} {\bibinfo {author} {\bibfnamefont {W.~K.}\ \bibnamefont {Wootters}},\ }\bibfield  {title} {\bibinfo {title} {Entanglement of formation of an arbitrary state of two qubits},\ }\href {https://doi.org/10.1103/PhysRevLett.80.2245} {\bibfield  {journal} {\bibinfo  {journal} {Phys. Rev. Lett.}\ }\textbf {\bibinfo {volume} {80}},\ \bibinfo {pages} {2245} (\bibinfo {year} {1998})}\BibitemShut {NoStop}%
\bibitem [{\citenamefont {Vidal}\ and\ \citenamefont {Werner}(2002)}]{Vidal}%
  \BibitemOpen
  \bibfield  {author} {\bibinfo {author} {\bibfnamefont {G.}~\bibnamefont {Vidal}}\ and\ \bibinfo {author} {\bibfnamefont {R.~F.}\ \bibnamefont {Werner}},\ }\bibfield  {title} {\bibinfo {title} {Computable measure of entanglement},\ }\href {https://doi.org/10.1103/PhysRevA.65.032314} {\bibfield  {journal} {\bibinfo  {journal} {Phys. Rev. A}\ }\textbf {\bibinfo {volume} {65}},\ \bibinfo {pages} {032314} (\bibinfo {year} {2002})}\BibitemShut {NoStop}%
\bibitem [{\citenamefont {Sengupta}\ \emph {et~al.}(2026)\citenamefont {Sengupta}, \citenamefont {Samtani}, \citenamefont {Girgvliani},\ and\ \citenamefont {Stojkovic}}]{Vortex109}%
  \BibitemOpen
  \bibfield  {author} {\bibinfo {author} {\bibfnamefont {A.}~\bibnamefont {Sengupta}}, \bibinfo {author} {\bibfnamefont {S.}~\bibnamefont {Samtani}}, \bibinfo {author} {\bibfnamefont {A.}~\bibnamefont {Girgvliani}},\ and\ \bibinfo {author} {\bibfnamefont {D.}~\bibnamefont {Stojkovic}},\ }\href@noop {} {\bibinfo {title} {{{CP} asymmetry and visible decay in $3+1$ neutrino oscillations on a quantum computer}}} (\bibinfo {year} {2026}),\ \Eprint {https://arxiv.org/abs/2609.27670} {arXiv:2609.27670 [hep-ph]} \BibitemShut {NoStop}%
\bibitem [{\citenamefont {Sherwin}(2018)}]{Vortex44}%
  \BibitemOpen
  \bibfield  {author} {\bibinfo {author} {\bibfnamefont {J.~A.}\ \bibnamefont {Sherwin}},\ }\bibfield  {title} {\bibinfo {title} {{Two-photon annihilation of twisted positrons}},\ }\href {https://doi.org/10.1103/PhysRevA.98.042108} {\bibfield  {journal} {\bibinfo  {journal} {Phys. Rev. A}\ }\textbf {\bibinfo {volume} {98}},\ \bibinfo {pages} {042108} (\bibinfo {year} {2018})}\BibitemShut {NoStop}%
\bibitem [{\citenamefont {Ivanov}\ and\ \citenamefont {Serbo}(2011)}]{Vortex06}%
  \BibitemOpen
  \bibfield  {author} {\bibinfo {author} {\bibfnamefont {I.~P.}\ \bibnamefont {Ivanov}}\ and\ \bibinfo {author} {\bibfnamefont {V.~G.}\ \bibnamefont {Serbo}},\ }\bibfield  {title} {\bibinfo {title} {{Scattering of twisted particles: Extension to wave packets and orbital helicity}},\ }\href {https://doi.org/10.1103/PhysRevA.84.033804} {\bibfield  {journal} {\bibinfo  {journal} {Phys. Rev. A}\ }\textbf {\bibinfo {volume} {84}},\ \bibinfo {pages} {033804} (\bibinfo {year} {2011})},\ \Eprint {https://arxiv.org/abs/1105.6244} {arXiv:1105.6244} \BibitemShut {NoStop}%
\bibitem [{\citenamefont {Karlovets}(2017)}]{Vortex12}%
  \BibitemOpen
  \bibfield  {author} {\bibinfo {author} {\bibfnamefont {D.~V.}\ \bibnamefont {Karlovets}},\ }\bibfield  {title} {\bibinfo {title} {{Scattering of wave packets with phases}},\ }\href {https://doi.org/10.1007/JHEP03(2017)049} {\bibfield  {journal} {\bibinfo  {journal} {J. High Energy Phys.}\ }\textbf {\bibinfo {volume} {2017}}\bibfield  {number} {\bibinfo  {number} { (03)},\ \bibinfo {pages} {049}},\ }\Eprint {https://arxiv.org/abs/1611.08302} {arXiv:1611.08302} \BibitemShut {NoStop}%
\bibitem [{\citenamefont {Karlovets}\ and\ \citenamefont {Serbo}(2020)}]{Vortex35}%
  \BibitemOpen
  \bibfield  {author} {\bibinfo {author} {\bibfnamefont {D.~V.}\ \bibnamefont {Karlovets}}\ and\ \bibinfo {author} {\bibfnamefont {V.~G.}\ \bibnamefont {Serbo}},\ }\bibfield  {title} {\bibinfo {title} {{Effects of the transverse coherence length in relativistic collisions}},\ }\href {https://doi.org/10.1103/PhysRevD.101.076009} {\bibfield  {journal} {\bibinfo  {journal} {Phys. Rev. D}\ }\textbf {\bibinfo {volume} {101}},\ \bibinfo {pages} {076009} (\bibinfo {year} {2020})},\ \Eprint {https://arxiv.org/abs/2002.00101} {arXiv:2002.00101} \BibitemShut {NoStop}%
\bibitem [{\citenamefont {Liu}\ and\ \citenamefont {Ivanov}(2023)}]{Vortex27}%
  \BibitemOpen
  \bibfield  {author} {\bibinfo {author} {\bibfnamefont {B.}~\bibnamefont {Liu}}\ and\ \bibinfo {author} {\bibfnamefont {I.~P.}\ \bibnamefont {Ivanov}},\ }\bibfield  {title} {\bibinfo {title} {{Threshold effects in high-energy vortex state collisions}},\ }\href {https://doi.org/10.1103/PhysRevA.107.063110} {\bibfield  {journal} {\bibinfo  {journal} {Phys. Rev. A}\ }\textbf {\bibinfo {volume} {107}},\ \bibinfo {pages} {063110} (\bibinfo {year} {2023})},\ \Eprint {https://arxiv.org/abs/2212.03624} {arXiv:2212.03624} \BibitemShut {NoStop}%
\bibitem [{\citenamefont {Liu}\ \emph {et~al.}(2025)\citenamefont {Liu}, \citenamefont {Liu}, \citenamefont {Ivanov},\ and\ \citenamefont {Ji}}]{Vortex16}%
  \BibitemOpen
  \bibfield  {author} {\bibinfo {author} {\bibfnamefont {S.}~\bibnamefont {Liu}}, \bibinfo {author} {\bibfnamefont {B.}~\bibnamefont {Liu}}, \bibinfo {author} {\bibfnamefont {I.~P.}\ \bibnamefont {Ivanov}},\ and\ \bibinfo {author} {\bibfnamefont {L.}~\bibnamefont {Ji}},\ }\bibfield  {title} {\bibinfo {title} {{Superkick effect in vortex scattering: M{\o}ller scattering}},\ }\href {https://doi.org/10.1103/qrfd-9356} {\bibfield  {journal} {\bibinfo  {journal} {Phys. Rev. A}\ }\textbf {\bibinfo {volume} {112}},\ \bibinfo {pages} {032814} (\bibinfo {year} {2025})},\ \Eprint {https://arxiv.org/abs/2503.08433} {arXiv:2503.08433} \BibitemShut {NoStop}%
\end{thebibliography}%
\end{document}